\documentclass{raa}

\usepackage{graphicx}
\usepackage{times}

\usepackage{amsmath}
\usepackage{amssymb}
\usepackage{siunitx}

\usepackage{natbib}
\usepackage{url}

\usepackage{booktabs}

\bibpunct{(}{)}{;}{a}{}{,}

\newcommand{\sunmass}{\ensuremath{\mathrm{M}_{\odot}}}

\begin{document}


\title{VLA Determination of the SiO Maser Position and Imaging of Thermal SiO Emission toward IRAS 19312+1950}

\volnopage{Vol.0 (20xx) No.0, 000--000}
\setcounter{page}{1}
\date{}


\author{
    Su Yuan\inst{1}
    \and
    Jun\mbox{-}ichi Nakashima\inst{1,2}
    \and
    Yong Zhang\inst{1,2}
    \and
    Chang Liu\inst{1}
}


\institute{
    School of Physics and Astronomy, Sun Yat-sen University,
    Tang Jia Wan, Zhuhai 519082, People's Republic of China;
    {\it junichin@mail.sysu.edu.cn}\\
    \and
    CSST Science Center for the Guangdong-Hong Kong-Macau Greater Bay Area,
    Sun Yat-sen University, 2 Duxue Road, Zhuhai 519082,
    Guangdong Province, People's Republic of China\\
    \vs\no
}


\abstract{
We present VLA Q-band observations of SiO $v=0$, 1, and 2, $J=1$--0 toward IRAS~19312+1950. The data yield the first absolute SiO maser position and the first interferometric image of thermal SiO $v=0$, $J=1$--0 emission. The $v=1$ and $v=2$ lines peak at $V_{\rm LSR}=55.0$ and $53.4~\mathrm{km\,s^{-1}}$, with additional components at $37.6$ and $44.6~\mathrm{km\,s^{-1}}$. The principal $v=1$ maser lies at ${\rm RA(J2000)}=19^{\rm h}33^{\rm m}24.243^{\rm s}$ and ${\rm Dec(J2000)}=+19^{\circ}56\arcmin55.59\arcsec$ (estimated absolute astrometric accuracy of order $0.1\arcsec$) and agrees with the thermal SiO peak and proper-motion-corrected VERA H$_2$O position. Thermal SiO is detected over approximately $V_{\rm LSR}=5$--$55~\mathrm{km\,s^{-1}}$ within the analyzed spectral range, with an uncertain low-velocity boundary. Its morphology varies with velocity; the strongest channels peak $1$--$3\arcsec$ northwest of the maser position. Compared with published BIMA $^{13}$CO maps, detected SiO is more centrally concentrated; their peaks and matched-velocity emission overlap. The central SiO-bearing system may be associated with a larger molecular environment. The observed morphology challenges a simple, uniform spherical mass-loss description, and the source's evolutionary nature remains unresolved.
\keywords{masers --- stars: individual: IRAS~19312+1950 --- circumstellar matter --- radio lines: stars --- ISM: molecules --- techniques: interferometric}
}


\authorrunning{Su Yuan et al.}
\titlerunning{VLA Imaging of SiO Emission toward IRAS 19312+1950}


\maketitle



\section{Introduction}
\label{sec:intro}

SiO, H$_2$O, and OH masers have been detected toward the infrared source IRAS~19312+1950 (hereafter I19312; \citealt{Nakashima_2000,Nakashima_2011}). This combination, especially the presence of SiO masers, is characteristic of oxygen-rich evolved stars undergoing active mass loss, including asymptotic giant branch (AGB) stars and red supergiants (RSGs) \citep[e.g.,][]{Habing:1996zz,Gray_2009}. Many properties of I19312 are broadly consistent with such a cool, molecule-rich circumstellar environment.

I19312 nevertheless shows several properties that are difficult to reconcile with an ordinary isolated evolved star. Nobeyama 45~m CO maps imply a total molecular-gas mass of 225--478~\sunmass{} \citep{Nakashima_2016}, far exceeding that expected from the mass loss of a single AGB star or RSG. Yet the molecular material appears spatially isolated rather than part of an extended star-forming complex. The source also has an isolated point-symmetric near-infrared nebula resembling structures around evolved stars \citep{Deguchi_2004,Murakawa_2007}. Methanol emission has been detected toward I19312 \citep{Deguchi_2004,Nakashima_2015}, but this alone does not establish a young stellar object (YSO), because methanol has also been reported toward an evolved star \citep{Olofsson_2017}.

A massive-YSO interpretation was proposed by \citet{Cordiner_2016}, but several observations complicate this interpretation. The VLBI parallax distance is $3.80^{+0.83}_{-0.58}$~kpc \citep{2011PASJ...63...81I}; at this distance, the inferred infrared luminosity excludes a low-mass YSO \citep{Nakashima_2016}. Known SiO-maser-emitting star-forming regions are associated with high-mass star formation \citep{1984AJ.....89.1833B,Zapata_2009,2016ApJ...826..157C}. However, neither radio free--free continuum nor Br$\gamma$ emission has been detected toward I19312 \citep[see, e.g.,][]{Nakashima_2011,Cordiner_2016}. Its 1612~MHz OH satellite line is also stronger than the 1665 and 1667~MHz main lines, unlike the usual pattern in massive YSOs \citep{Nakashima_2011,Edris_2007}. In addition, earlier molecular-line studies reported a relatively high $^{13}$C abundance, or equivalently a low $^{12}$C/$^{13}$C ratio \citep{Nakashima_2004,Deguchi_2004,Qiu_2023}, favoring evolved-star material. Nevertheless, the large molecular mass remains inconsistent with a normal AGB or RSG envelope. One proposed possibility is an evolved star physically associated with, or projected against, a molecular cloud at a similar systemic velocity \citep{Nakashima_2016}.

More recently, \citet{Gong_2026}, who refer to I19312 as the Nakashima--Deguchi object (NDO), presented continuum and molecular-line observations obtained with the IRAM~30~m telescope, APEX, and the Submillimeter Array (SMA). They derived a dust temperature of $25\pm2$~K and a total gas mass of $220\pm21~\sunmass$, resolved the millimeter continuum emission into at least four dust-continuum cores, and detected the deuterated molecules DCO$^+$, DCN, DNC, and HDCO. They also identified a compact high-velocity outflow whose morphology is more consistent with a wide-angle bipolar flow than with spherical expansion. Their C$^{18}$O/$^{13}$C$^{18}$O measurements yielded a lower limit of ${}^{12}\mathrm{C}/{}^{13}\mathrm{C}>35$, which does not confirm the previously reported low ratios. On this basis, they argued that a substantial fraction of the surrounding material is cold interstellar gas associated with a star-forming environment and proposed I19312 as a candidate Orion~KL analog. Their Orion~KL analogy concerns the surrounding molecular environment and outflow phenomenology, while the evolutionary identity of the central object remains open, including scenarios involving an evolved source embedded in or interacting with interstellar material.

\citet{Qiu_2023} proposed I19312 as a possible red-nova remnant (RNR). Merger remnants can develop cool molecular envelopes \citep{Kami_ski_2018}, and SiO masers have been detected in a merger-related object \citep{Deguchi_2005}. Established RNRs, including CK~Vul, V1309~Sco, OGLE-2002-BLG-360, V838~Mon, and V4332~Sgr, have direct or historical evidence of eruptions \citep{Kami_ski_2015,Tylenda_2011,Tylenda_2016,Tylenda_2013,Tylenda_2006,Kami_ski_2021,Tylenda_2015}; equivalent evidence has not been reported for I19312. Infrared properties also overlap with those of evolved stars \citep{Kami_ski_2020}, leaving this classification uncertain.

Long-term monitoring of the OH, H$_2$O, and SiO masers likewise gives a mixed picture \citep{Feng_2025}: the OH masers show evolved-star-like properties, whereas the H$_2$O masers indicate molecular outflow activity. That study concluded that the evolutionary status of I19312 remains unresolved and emphasized the need for high-angular-resolution interferometric observations.

The spatial distribution and astrometry of SiO emission provide particularly useful constraints. Vibrationally excited SiO masers arise in the compact inner circumstellar regions of oxygen-rich evolved stars, whereas ground-vibrational-state SiO lines can trace thermal SiO-bearing gas on larger scales \citep{Habing:1996zz,Gray_2009,Bujarrabal_1986}. Previous high-resolution observations clearly detected the redshifted SiO maser components and tentatively detected a blueshifted component \citep{Nakashima_2011}, but did not determine an absolute SiO maser position. The thermal SiO $v=0$, $J=1$--0 emission toward I19312 had also not previously been imaged interferometrically.

We present Karl G. Jansky Very Large Array (VLA) Q-band observations of the SiO $v=0$, 1, and 2, $J=1$--0 lines toward I19312. We determine an absolute SiO maser position, image the thermal $v=0$ emission interferometrically for the first time, and examine its velocity-dependent structure. Comparison with previously published molecular-line maps and the model of \citet{Qiu_2023} places these results in the broader molecular environment.

\section{Observations and Data Reduction}
\label{sec:Obs}

I19312 was observed with the VLA in the Q band in the D configuration under project 17A-132. The frequency setup covered the SiO $J=1$--0 transitions in $v=0$, 1, and 2. Throughout this paper, velocities are quoted in the radio definition in the kinematic local-standard-of-rest frame. Previous studies have used slightly different representative velocities for I19312 (Table~\ref{tab:systemic-velocity}), reflecting in part the distinction between broad and narrow molecular-line components. \citet{Nakashima_2005} described a change in the spatial distribution of narrow $^{13}$CO and C$^{18}$O emission around $V_{\rm LSR}\simeq36.5~\mathrm{km\,s^{-1}}$, while \citet{Nakashima_2016} adopted a $^{13}$CO $J=1$--0 peak near $35~\mathrm{km\,s^{-1}}$ as the systemic velocity of the central maser source. \citet{Qiu_2023} found that the fitted narrow molecular-line components have a mean velocity of about $36.5~\mathrm{km\,s^{-1}}$ and a line-to-line standard deviation of $0.7~\mathrm{km\,s^{-1}}$. More recently, \citet{Gong_2026} identified a prominent narrow molecular component (N2) near $36.5~\mathrm{km\,s^{-1}}$ in multiple transitions. We therefore adopt $V_{\rm sys}=36.5~\mathrm{km\,s^{-1}}$ as a consistent reference for comparing our SiO data with the narrow molecular component discussed in these studies. This working reference is not a direct measurement of the central star's center-of-mass velocity. The peak channel of our asymmetric thermal SiO profile, $V_{\rm p}=37.7~\mathrm{km\,s^{-1}}$, is likewise not taken to define the systemic velocity. Adopting $35~\mathrm{km\,s^{-1}}$ instead would change relative velocities by $1.5~\mathrm{km\,s^{-1}}$ but not the measured LSR velocities or spatial morphologies; the blue/red classification of weak features close to the systemic velocity should therefore remain tentative.

\begin{table}[!htbp]
\centering
\caption{Representative LSR Velocities Reported for I19312.}
\label{tab:systemic-velocity}
\small
\begin{tabular}{@{}p{0.28\linewidth}p{0.14\linewidth}p{0.51\linewidth}@{}}
\hline
Reference & $V_{\rm LSR}$ & Velocity definition or observational basis \\
 & ($\mathrm{km\,s^{-1}}$) & \\
\hline
\citet{Nakashima_2005} & $\sim36.5$ & Reference velocity for the change in the spatial distribution of narrow $^{13}$CO and C$^{18}$O emission. \\
\citet{Nakashima_2016} & $\sim35$ & $^{13}$CO $J=1$--0 line peak; adopted velocity of the central maser source. \\
\citet{Cordiner_2016} & $36.2$ & Peak velocity of the optically thinner $^{13}$CO and C$^{18}$O lines, coincident with the CO self-absorption dip. \\
\citet{Qiu_2023} & $\sim36.5$ & Mean of narrow molecular-line velocities; standard deviation $0.7~\mathrm{km\,s^{-1}}$. \\
\citet{Feng_2025} & $\sim35$ & Adopted reference velocity for the maser profiles. \\
\citet{Gong_2026} & $36.5$ & Adopted velocity of the dominant narrow molecular-line component (N2). \\
\hline
\end{tabular}
\vspace{1mm}
\begin{minipage}{0.93\linewidth}
\footnotesize
Notes. The listed values represent different observational quantities, including adopted reference velocities, molecular-line peaks, and a reference velocity for changes in narrow-line spatial morphology. They are not independent measurements of the central star's center-of-mass velocity.
\end{minipage}
\end{table}

The observations were conducted in four sessions on 2017 April 29 and May 1, 5, and 7, with a total on-source integration time of approximately 8~hr. The 3-bit samplers were configured with four basebands near 44 and 48~GHz in full-polarization mode. The setup comprised 54 spectral windows (SPWs): six narrow SPWs for spectral-line observations and 48 broad SPWs for continuum measurements.

SPW~34 covered 42.810--42.826~GHz and included SiO $v=2$, $J=1$--0; SPW~35 covered 43.112--43.128~GHz and included SiO $v=1$, $J=1$--0; and SPW~36 covered 43.414--43.430~GHz and included SiO $v=0$, $J=1$--0. Each of these SPWs had a 16~MHz bandwidth and 256 native channels, giving a channel spacing of 62.5~kHz, or approximately $0.43$--$0.44~\mathrm{km\,s^{-1}}$. The remaining three narrow SPWs are not analyzed here. Each broad SPW had a 128~MHz bandwidth and 64 channels; the 48 broad SPWs therefore provided a total nominal continuum bandwidth of 6.14~GHz. All four polarization products (RR, RL, LR, and LL) were recorded for every SPW.

\begin{figure}[!htbp]
\centering
\includegraphics[width=0.6\linewidth]{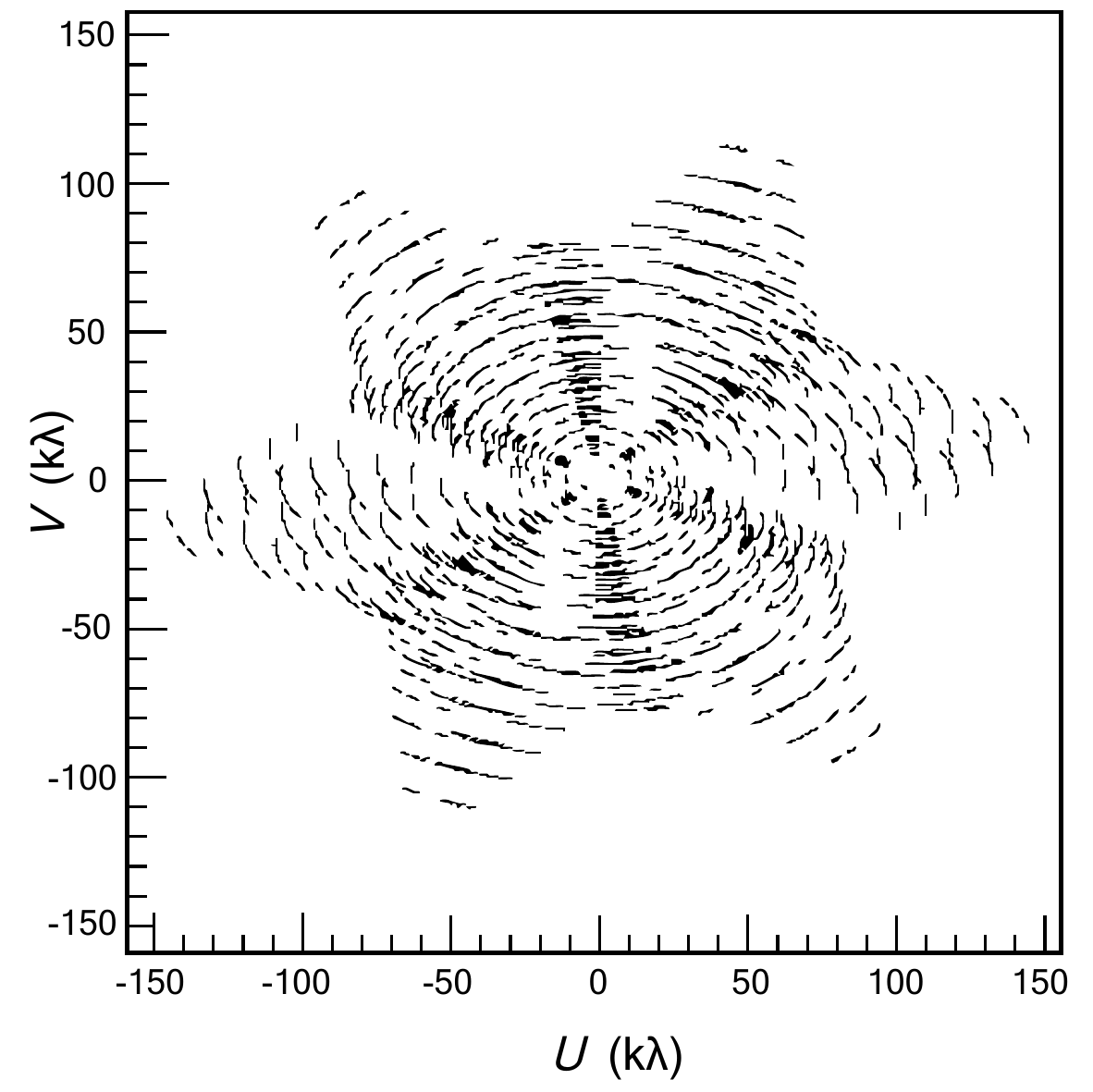}
\caption{Combined $uv$ coverage of the VLA Q-band D-configuration observations of I19312 under project 17A-132. The data were obtained in four sessions on 2017 April 29 and May 1, 5, and 7. This coverage provides sensitivity to compact and moderately extended SiO emission.}
\label{UV-coverage}
\end{figure}

Figure~\ref{UV-coverage} shows the combined $uv$ coverage of the four observing sessions. 3C286 served as the flux-density and bandpass calibrator, while J1925+2106 served as the complex-gain calibrator. The angular separation between J1925+2106 and I19312 is $2.09^{\circ}$.

Calibration and imaging were performed with the Common Astronomy Software Applications package (CASA), version 6.5.5.21 \citep{CASA_Team_2022}. Following standard flagging, we calibrated the flux-density scale, bandpass response, and time-dependent complex gains. The three SiO SPWs were imaged independently. The $v=1$ and $v=2$, $J=1$--0 maser cubes were imaged using Briggs weighting with robust $=0$ and a pixel size of $0.04\arcsec$, while the thermal SiO $v=0$, $J=1$--0 cube used natural weighting and a pixel size of $0.30\arcsec$.

Continuum subtraction was performed separately for the four observing epochs in the visibility domain using the CASA task \texttt{uvcontsub} with a zero-order polynomial fit (\texttt{fitorder=0}). For the thermal SiO spectral window (SPW 36), the continuum was determined from line-free channels on the high-velocity side of the line: channels 4--24 for three epochs and 4--29 for the remaining epoch. The residual continuum-subtracted visibility baseline in these line-free channels was checked and found consistent with zero within the noise.

For the spectral analysis, four adjacent native channels were averaged in each of the SiO $v=0$, $v=1$, and $v=2$, $J=1$--0 cubes, giving 64 channels and a nominal frequency channel spacing of approximately 250~kHz. The corresponding velocity channel spacings are approximately 1.726, 1.738, and $1.750~\mathrm{km\,s^{-1}}$ for $v=0$, $v=1$, and $v=2$, respectively. These values represent channel sampling rather than a measurement of the effective spectral resolution. The thermal SiO cube has a typical rms noise of $1.7~\mathrm{mJy\,beam^{-1}}$ per channel. The natural-weighted thermal SiO spectral cube was imaged using SPW~36 channels 20--60. The synthesized beams and noise levels of the thermal SiO cube and velocity-integrated products are given in the corresponding figure captions.

The nominal minimum antenna separation in the VLA D configuration is $B_{\rm min}\simeq35$~m \citep{NRAO_OSS_2017B}. At the thermal SiO observing frequency of $\nu\simeq43.42$~GHz ($\lambda\simeq6.9$~mm), the approximate maximum recoverable angular scale is $\theta_{\rm MRS}\simeq0.6\lambda/B_{\rm min}\simeq25\arcsec$. For comparison, the NRAO VLA Observational Status Summary (2017B) lists a largest angular scale of $32\arcsec$ at 45~GHz for the D configuration (about $33\arcsec$ when scaled to 43.42~GHz). These estimates reflect different approximate criteria rather than a sharp cutoff; recovery of extended emission also depends on the actual $uv$ coverage, imaging weights, and source surface-brightness distribution.

\section{Results}
\label{sec:results}

\subsection{SiO Maser Emission}

\subsubsection{SiO Maser Spectra}
\label{sec:maser_spectra}

\begin{figure}[!htbp]
\centering
\includegraphics[width=0.7\linewidth]{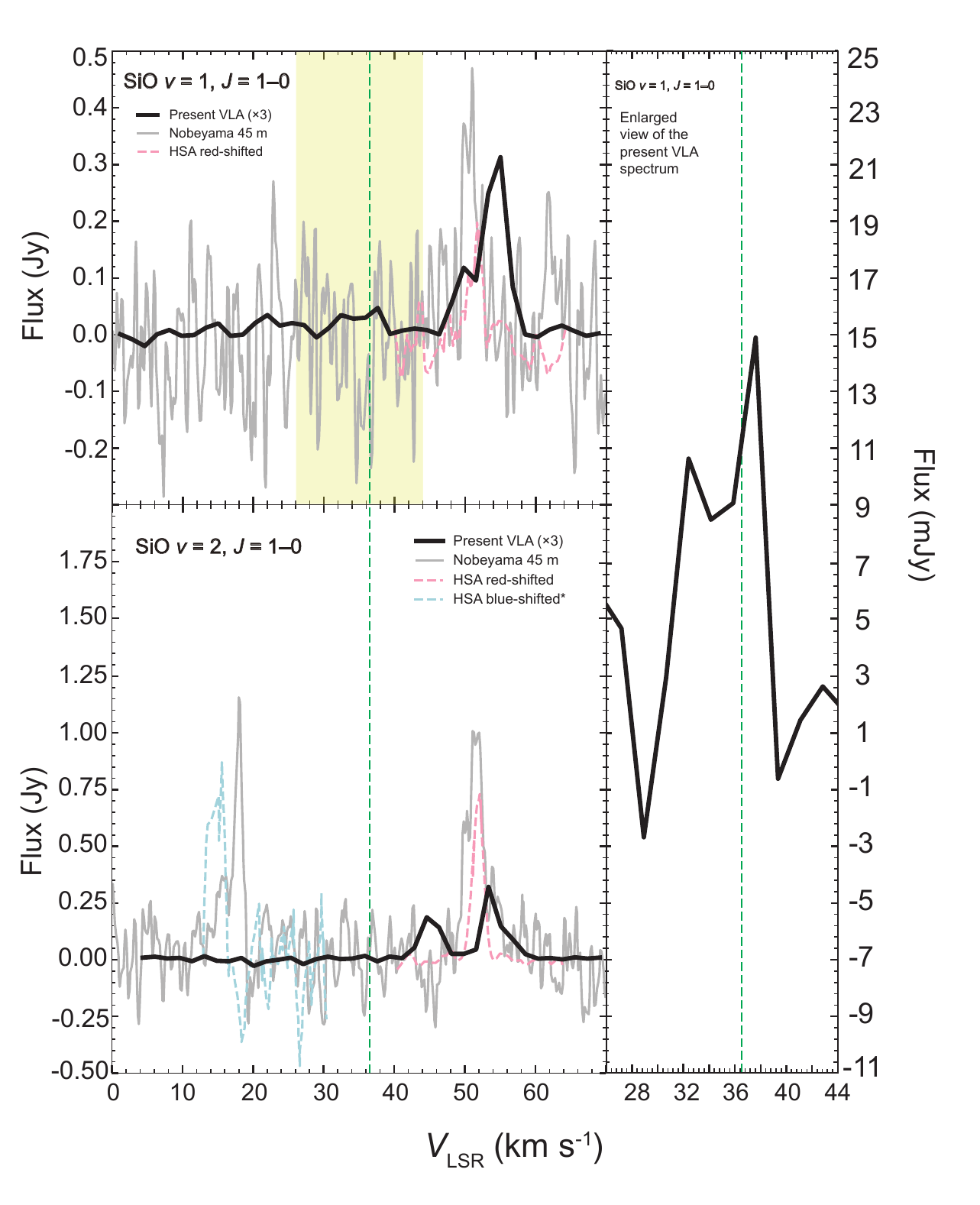}
\caption{SiO $J=1$--0 maser spectra in $v=1$ (upper left) and $v=2$ (lower left), with an enlarged view of the near-systemic $v=1$ feature (right). Black: VLA spectra from a $5\arcsec$-diameter aperture centered at ${\rm RA(J2000)}=19^{\rm h}33^{\rm m}24.244090^{\rm s}$ and ${\rm Dec(J2000)}=+19^{\circ}56\arcmin55.581165\arcsec$, multiplied by 3 in the left panels and unscaled (mJy) in the right panel. Gray: Nobeyama 45~m spectra \citep{Nakashima_2007}; red/blue: 2005 May 1 HSA redshifted/blueshifted profiles \citep{Nakashima_2011}, sampled from the published figures for qualitative profile comparison. The tentative blueshifted HSA $v=2$ feature (asterisk) is multiplied by 40. The yellow band marks the range enlarged at right ($26.0$--$44.0~\mathrm{km\,s^{-1}}$). Green dashed lines indicate $V_{\rm sys}=36.5~\mathrm{km\,s^{-1}}$. Quoted VLA flux densities refer to the unscaled spectra.}
\label{maser_compare}
\end{figure}

Figure~\ref{maser_compare} shows the SiO $v=1$ and $v=2$, $J=1$--0 maser spectra. The VLA spectra were extracted from the final CLEAN cubes using the same $5\arcsec$-diameter circular aperture centered at ${\rm RA(J2000)}=19^{\rm h}33^{\rm m}24.244090^{\rm s}$ and ${\rm Dec(J2000)}=+19^{\circ}56\arcmin55.581165\arcsec$ for both transitions. For display, the VLA spectra in the left panels are multiplied by 3, whereas the enlarged $v=1$ spectrum in the right panel is unscaled and plotted in mJy. All flux densities quoted below refer to the original unscaled spectra.

To assess the aperture dependence, we compared diameters of $2\arcsec$, $5\arcsec$, $10\arcsec$, and $20\arcsec$ using a common center. The principal $v=1$ and $v=2$ peak flux densities increase by 23.4\% and 23.8\%, respectively, from $2\arcsec$ to $5\arcsec$, but change by less than 1.5\% from $5\arcsec$ to $10\arcsec$. At $20\arcsec$ the two peak flux densities are 98.5 and 107.9~mJy, compared with 104.6 and 107.1~mJy at $5\arcsec$. We therefore adopt $5\arcsec$ to recover nearly all of the measured principal peak emission without unnecessarily increasing the contribution from surrounding noise and imaging residuals. This stability applies to the main peaks; weak features, line wings, and velocity-integrated fluxes can be more aperture-dependent.

The principal $v=1$ feature peaks at $V_{\rm p}=55.0~\mathrm{km\,s^{-1}}$, with an aperture-integrated flux density of $S_{\rm p}=104.6~\mathrm{mJy}$. A weak near-systemic feature peaks at $37.6~\mathrm{km\,s^{-1}}$ with an aperture-integrated flux density of 14.9~mJy. The feature is spatially unresolved at the angular resolution and sensitivity of the present observations (Section~\ref{sec:maser_positions}). Its peak-channel CLEAN image has a peak intensity of $17.4~\mathrm{mJy\,beam^{-1}}$ and a local rms of $1.91~\mathrm{mJy\,beam^{-1}}$, giving an image-plane S/N of about 9.1; the corresponding $5\arcsec$ aperture-integrated spectral S/N is about 4.1.

The principal $v=2$ feature peaks at $V_{\rm p}=53.4~\mathrm{km\,s^{-1}}$, with an aperture-integrated flux density of $S_{\rm p}=107.1~\mathrm{mJy}$. A secondary component peaks at $44.6~\mathrm{km\,s^{-1}}$ with an aperture-integrated flux density of 62.4~mJy and is also present in adjacent channels. Its peak-channel CLEAN image has an image-plane S/N of about 24.1, while its $5\arcsec$ aperture-integrated spectral S/N is about 22.6. This component remains redshifted relative to $V_{\rm sys}$ but lies on the lower-velocity side of the principal $v=2$ peak.

The HSA and Nobeyama profiles in Figure~\ref{maser_compare} provide a historical comparison of velocity components. The principal VLA peaks occur at slightly higher velocities than the HSA redshifted peaks (51.9 and $52.1~\mathrm{km\,s^{-1}}$ for $v=1$ and $v=2$) and the approximate Nobeyama peaks ($50$ and $52~\mathrm{km\,s^{-1}}$). Differences in observing epoch, spectral sampling, angular resolution, and flux recovery limit this comparison to profile shape rather than absolute flux or intrinsic line width.

The $v=1$ feature at $37.6~\mathrm{km\,s^{-1}}$ and the $v=2$ component at $44.6~\mathrm{km\,s^{-1}}$ have no clear counterparts in the published spectra of \citet{Nakashima_2007,Nakashima_2011,Feng_2025}. Given maser variability and instrumental differences, this establishes their detection in the present data rather than their first appearance in time. The tentative HSA blueshifted $v=2$ feature at $15.7~\mathrm{km\,s^{-1}}$ is distinct from the present $44.6~\mathrm{km\,s^{-1}}$ component.

Historical measurements compiled by \citet{Feng_2025} generally show a stronger $v=2$, $J=1$--0 maser than $v=1$. Here the principal $v=1$ and $v=2$ peaks are nearly equal, with aperture-integrated flux densities of 104.6 and 107.1~mJy, respectively, and $S_{\rm p}(v=2)/S_{\rm p}(v=1)\simeq1.02$. Maser pumping, velocity coherence, and beaming can all affect this ratio \citep{Gray_2009,Feng_2025}. The peaks also occur at different velocities ($55.0$ and $53.4~\mathrm{km\,s^{-1}}$), while the historical observations have heterogeneous angular resolutions and flux recovery. The near-unity ratio is therefore an observational result rather than evidence for a uniquely unusual excitation state.

\subsubsection{Absolute Positions of the SiO Maser Components}
\label{sec:maser_positions}

We determined the positions of the principal SiO $v=1$ and $v=2$, $J=1$--0 maser components by fitting two-dimensional Gaussians to the peak-channel images in the restored CLEAN cubes used for the spectral analysis. At radio-definition LSR velocities of $55.0$ and $53.4~\mathrm{km\,s^{-1}}$, the fitted J2000 positions are ${\rm RA}=19^{\rm h}33^{\rm m}24.243174^{\rm s}$, ${\rm Dec}=+19^{\circ}56\arcmin55.58576\arcsec$ for $v=1$, and ${\rm RA}=19^{\rm h}33^{\rm m}24.242887^{\rm s}$, ${\rm Dec}=+19^{\circ}56\arcmin55.57551\arcsec$ for $v=2$. Using independently measured off-source rms noise, the formal one-sigma east--west and north--south fitting uncertainties are $(0.0089,0.0120)\arcsec$ and $(0.0086,0.0104)\arcsec$, respectively. We adopt the $v=1$ centroid, approximately $19^{\rm h}33^{\rm m}24.243^{\rm s}$, $+19^{\circ}56\arcmin55.59\arcsec$, as the representative SiO maser position. These formal errors describe fitting precision and do not include absolute astrometric systematics.

To assess repeatability, we independently imaged the calibrated data for all four epochs with common imaging and fitting settings (Table~\ref{tab:comment7-astrometry}). The radial rms scatter about each transition's unweighted mean position is $0.042\arcsec$ for $v=1$ and $0.038\arcsec$ for $v=2$. Using the tabulated $1\sigma$ errors and treating the east--west and north--south errors as independent, weighted constant-position fits give $\chi^2=14.59$ and $13.11$ for six degrees of freedom ($p=0.024$ and $0.041$) for $v=1$ and $v=2$, respectively. Thus, both sets of positions show more scatter than expected from the quoted independent formal errors alone. These descriptive tests neglect within-epoch positional-error correlations and any calibration systematics. Moreover, the $v=2$ peak channel changes from $53.358~\mathrm{km\,s^{-1}}$ in the first two epochs to $55.108~\mathrm{km\,s^{-1}}$ in the last two; the fitted positions may therefore sample different maser spots. We cannot attribute the variations uniquely to calibration residuals, spectral-component changes, or intrinsic maser variability.

\begin{table}[!htbp]
\centering
\small
\caption{SiO Maser Astrometry at Four Observing Epochs.}
\label{tab:comment7-astrometry}
\begin{tabular}{lrrrrrr}
\hline
Date (UT) & $v$ & $V_{\rm LSR}$ & R.A. (s) & Dec. ($\arcsec$) & $\sigma_E$ & $\sigma_N$ \\
 & & (km s$^{-1}$) & & & (mas) & (mas) \\
\hline
2017-04-29 & 1 & 55.010 & 24.24338 & 55.5959 & 12.3 & 19.6 \\
2017-04-29 & 2 & 53.358 & 24.24270 & 55.6094 & 11.1 & 15.1 \\
2017-05-01 & 1 & 55.010 & 24.24408 & 55.5737 & 11.2 & 22.5 \\
2017-05-01 & 2 & 53.358 & 24.24455 & 55.6342 & 11.3 & 20.7 \\
2017-05-05 & 1 & 55.010 & 24.24013 & 55.6120 & 17.5 & 24.5 \\
2017-05-05 & 2 & 55.108 & 24.24568 & 55.5795 & 14.9 & 20.0 \\
2017-05-07 & 1 & 55.010 & 24.24578 & 55.5305 & 19.6 & 36.5 \\
2017-05-07 & 2 & 55.108 & 24.23984 & 55.6338 & 31.7 & 40.2 \\
\hline
\end{tabular}
\par\smallskip
\begin{minipage}{0.95\linewidth}
\footnotesize
\textit{Notes.} Positions are given in J2000 equatorial coordinates, measured at the UT observing dates listed in the first column; J2000 specifies the coordinate reference system, not the observing epoch. R.A. is expressed as seconds after $19^{\rm h}33^{\rm m}$ and declination as arcseconds after $+19^{\circ}56\arcmin$. The column $v$ denotes the vibrational state of the SiO $J=1$--0 transition. The quantities $\sigma_E$ and $\sigma_N$ are formal $1\sigma$ sky-position uncertainties in the east--west and north--south directions, respectively, in mas; absolute astrometric systematic errors are excluded. Velocities use the radio-definition LSRK convention. The $v=2$ peak channels differ between the first two epochs ($53.358~\mathrm{km\,s^{-1}}$) and the last two ($55.108~\mathrm{km\,s^{-1}}$), so the fitted positions do not necessarily trace the same maser spot across all epochs.
\end{minipage}
\end{table}

The absolute astrometric accuracy is estimated to be of order $0.1\arcsec$, guided by the typical phase-referenced VLA performance at the present $\sim1.4\arcsec$ synthesized beam size \citep{NRAO_OSS_2017B_Astrometry}. This is an empirical accuracy scale, not a measured one-sigma systematic-error budget or a guaranteed upper limit. Relevant systematics include Q-band atmospheric and phase-transfer residuals, the $2.09^{\circ}$ target--calibrator separation (J1925+2106), calibrator position/structure, and residual spectral-window registration errors. The observed epoch-to-epoch scatter does not constrain systematic offsets common to all epochs.

In the combined CLEAN images, the nominal $v=2$ minus $v=1$ offset is $(-0.0040,-0.0102)\arcsec$ in east--west and north--south coordinates, giving a separation of $0.011\arcsec$. It is not statistically significant when evaluated with the formal positional covariance ($\chi^2=0.58$ for two degrees of freedom). No reproducible systematic offset between the transitions is established; the inter-SPW registration accuracy is not independently calibrated. Moreover, the two principal features occur at different velocities and need not trace the same physical maser spot.

We also examined the weaker components. For the $v=1$ near-systemic feature, we integrated channels centered from 34.1 to $37.6~\mathrm{km\,s^{-1}}$. The channel-integrated image shows no statistically significant spatial extension beyond the synthesized beam (approximately $1.40\arcsec \times 1.22\arcsec$ at P.A.~$=-13.8^\circ$). In the channel centered at $37.6~\mathrm{km\,s^{-1}}$, the image-plane S/N is approximately 9.1, whereas the $5\arcsec$ aperture-integrated spectral S/N is approximately 4.1. The Gaussian-fit centroid of the channel-integrated image is used only as a consistency check; within the measurement uncertainties, it shows no significant positional offset from the principal $v=1$ maser component at $55.0~\mathrm{km\,s^{-1}}$. For the secondary $v=2$ component, we integrated the channels centered at 44.6 and $46.4~\mathrm{km\,s^{-1}}$, including their finite velocity widths, and fitted the resulting image. Its position is consistent within the uncertainties with that of the principal $v=2$ component.

\subsection{Thermal SiO Emission}

\subsubsection{Thermal SiO Spectrum and Comparison with the Nobeyama Spectrum}
\label{sec:thermal-spectrum}

\begin{figure}[!htbp]
\centering
\includegraphics[width=0.95\linewidth]{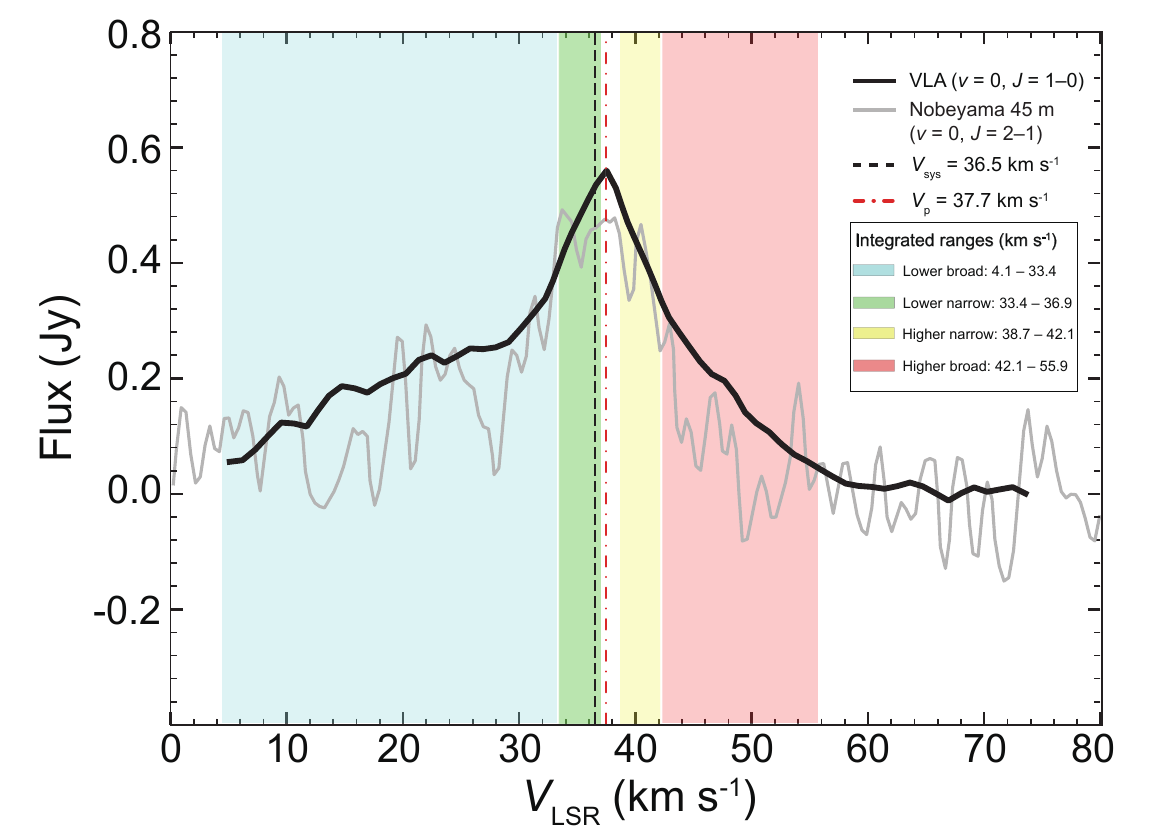}
\caption{VLA SiO $v=0$, $J=1$--0 spectrum (black) from a $15\arcsec$-diameter aperture centered on the VLA phase center, compared qualitatively with the Nobeyama 45~m SiO $v=0$, $J=2$--1 profile (gray; \citealt{Deguchi_2004}). The dashed and dash-dotted lines mark $V_{\rm sys}=36.5$ and $V_{\rm p}=37.7~\mathrm{km\,s^{-1}}$. Shaded groups used in Figure~\ref{Narrow_Broad} are lower broad (blue; $4.1$--$33.4$), lower narrow (light green; $33.4$--$36.9$), higher narrow (yellow; $38.7$--$42.1$), and higher broad (red; $42.1$--$55.9~\mathrm{km\,s^{-1}}$). The $37.7~\mathrm{km\,s^{-1}}$ channel is omitted from both narrow groups; the groups have no overlapping channels.}
\label{thermal_compare}
\end{figure}

The present VLA observations provide the first interferometric detection and imaging of the thermal SiO $v=0$, $J=1$--0 line toward I19312. Figure~\ref{thermal_compare} compares the VLA spectrum with the Nobeyama 45~m SiO $v=0$, $J=2$--1 profile sampled from Figure~4 of \citet{Deguchi_2004}. Because the spectra correspond to different transitions, telescopes, beam sizes, epochs, and calibration scales, the Nobeyama profile is used only as a qualitative reference for the line shape and velocity extent, not for a direct flux-density, missing-flux, or excitation comparison.

The VLA spectrum peaks at $S_{\rm p}=0.579~\mathrm{Jy}$ in the channel centered at $V_{\rm p}=37.7~\mathrm{km\,s^{-1}}$; this is the maximum sampled channel rather than a fitted peak. The rms estimated from line-free channels at $V_{\rm LSR}=61.9$--$74.0~\mathrm{km\,s^{-1}}$ is $1.36\times10^{-2}~\mathrm{Jy}$. Emission exceeds $3\sigma$ in channels centered from approximately 5.0 to $55.0~\mathrm{km\,s^{-1}}$. In the lowest channel included in the analyzed cube, centered at $5.0~\mathrm{km\,s^{-1}}$, the flux density is $0.059~\mathrm{Jy}$ and S/N $\simeq4.3$. Because the emission is still detected at this velocity, $5.0~\mathrm{km\,s^{-1}}$ is the lowest detected velocity within the analyzed range, not necessarily the intrinsic low-velocity boundary. The full extent and integrated intensity of the low-velocity wing therefore remain uncertain. At $55.0~\mathrm{km\,s^{-1}}$, the flux density is $0.060~\mathrm{Jy}$ and S/N $\simeq4.4$, whereas the next channel at $56.7~\mathrm{km\,s^{-1}}$ has S/N $\simeq2.8$ and is below $3\sigma$.

We tested $10\arcsec$, $15\arcsec$, $20\arcsec$, and $25\arcsec$-diameter apertures at the same thermal SiO extraction center. The $15\arcsec$ aperture gives a peak flux density of 0.579~Jy and a channel-width-weighted velocity-integrated flux of $12.365~\mathrm{Jy\,km\,s^{-1}}$ over $V_{\rm LSR}=4.1$--$55.9~\mathrm{km\,s^{-1}}$. At $10\arcsec$ the corresponding values decrease to 0.471~Jy and $10.171~\mathrm{Jy\,km\,s^{-1}}$, indicating missed emission. Increasing the diameter from $15\arcsec$ to $20\arcsec$ decreases the peak by 1.4\% and the integrated flux by 3.5\%; at $25\arcsec$, both decrease further, consistent with additional contributions from surrounding imaging residuals and negative regions. We therefore retain $15\arcsec$ as a practical extraction aperture. These measurements refer to the sampled interferometric image cube and do not guarantee recovery of flux on spatial scales filtered out by the array.

The VLA and Nobeyama profiles are broadly similar and asymmetric around the systemic velocity. The observed low-velocity cutoff prevents a measurement of the full extent of the SiO wing.

\begin{figure}[!htbp]
\centering
\includegraphics[width=1\linewidth]{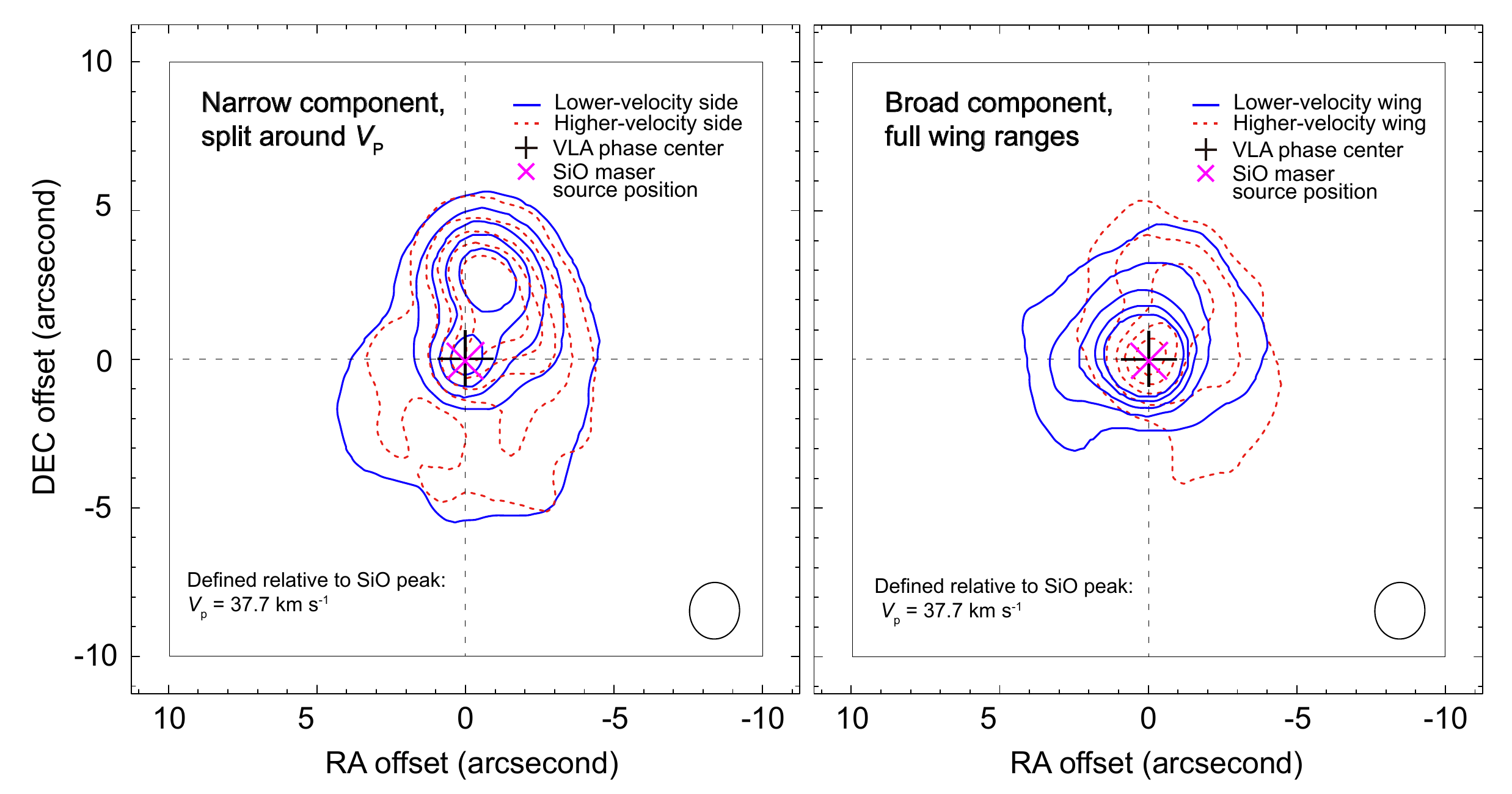}
\caption{Velocity-integrated SiO $v=0$, $J=1$--0 maps grouped around $V_{\rm p}=37.7~\mathrm{km\,s^{-1}}$. Left: lower (blue solid; $33.4$--$36.9$) and higher (red dashed; $38.7$--$42.1~\mathrm{km\,s^{-1}}$) narrow components, excluding the peak channel. Right: lower (blue; $4.1$--$33.4$) and higher (red; $42.1$--$55.9~\mathrm{km\,s^{-1}}$) broad wings. The plus sign marks the VLA phase center, the magenta cross the SiO maser position, and the gray dashed lines zero coordinate offsets. Contours start at $5\sigma$ and increase by $4\sigma$; the rms values (lower narrow, higher narrow, lower broad, higher broad) are $6.32\times10^{-3}$, $6.09\times10^{-3}$, $2.68\times10^{-2}$, and $1.34\times10^{-2}~\mathrm{Jy\,beam^{-1}\,km\,s^{-1}}$, respectively. Beams are shown at lower right.}
\label{Narrow_Broad}
\end{figure}

The four groups used in Figure~\ref{Narrow_Broad} are defined relative to the SiO peak at $V_{\rm p}=37.7~\mathrm{km\,s^{-1}}$, rather than $V_{\rm sys}$. The lower broad wing ($4.1$--$33.4~\mathrm{km\,s^{-1}}$) includes 17 channels centered at 5.0, 6.7, 8.4, 10.1, 11.9, 13.6, 15.3, 17.0, 18.8, 20.5, 22.2, 23.9, 25.7, 27.4, 29.1, 30.8, and $32.6~\mathrm{km\,s^{-1}}$. The lower and higher narrow selections contain channels centered at 34.3 and 36.0, and 39.5 and $41.2~\mathrm{km\,s^{-1}}$, respectively. The higher broad wing ($42.1$--$55.9~\mathrm{km\,s^{-1}}$) contains eight channels centered at 42.9, 44.6, 46.4, 48.1, 49.8, 51.6, 53.3, and $55.0~\mathrm{km\,s^{-1}}$. Each integral includes the channel widths; the $37.7~\mathrm{km\,s^{-1}}$ peak channel is omitted from the two narrow groups. Thus, ``lower'' and ``higher'' refer to the line peak, not necessarily to blueshift and redshift relative to the adopted systemic velocity.

These peak-referenced groups are distinct from the intervals used in Section~\ref{sec:comparison-tracers} to match the published BIMA CS, SO, and $^{13}$CO maps of \citet{Nakashima_2005}. In particular, the present SiO peak lies within the higher-velocity BIMA comparison intervals of $37.0$--$39.0~\mathrm{km\,s^{-1}}$ for CS and SO and $37.0$--$38.0~\mathrm{km\,s^{-1}}$ for $^{13}$CO.

\subsubsection{Velocity-Dependent Spatial Distribution of the Thermal SiO Emission}
\label{sec:sio-velocity-morphology}

The four maps in Figure~\ref{Narrow_Broad} show the SiO distribution over the velocity selections defined above. All are centrally concentrated, while their contour shapes and extensions change with velocity.

The lower broad-wing map is limited by the analyzed spectral boundary, and faint extensions are sensitive to the imaging noise. The robust result is the velocity-dependent structure of the detected emission.

The change in morphology motivates the kinematic discussion in Section~\ref{sec:discussion_thermal}; the present maps alone provide no unique geometric interpretation.

\subsubsection{Integrated-Intensity Map, Channel Maps, and Positional Relationship with the SiO Masers}
\label{sec:sio-maps}

\begin{figure}[!htbp]
\centering
\includegraphics[width=0.87\linewidth]{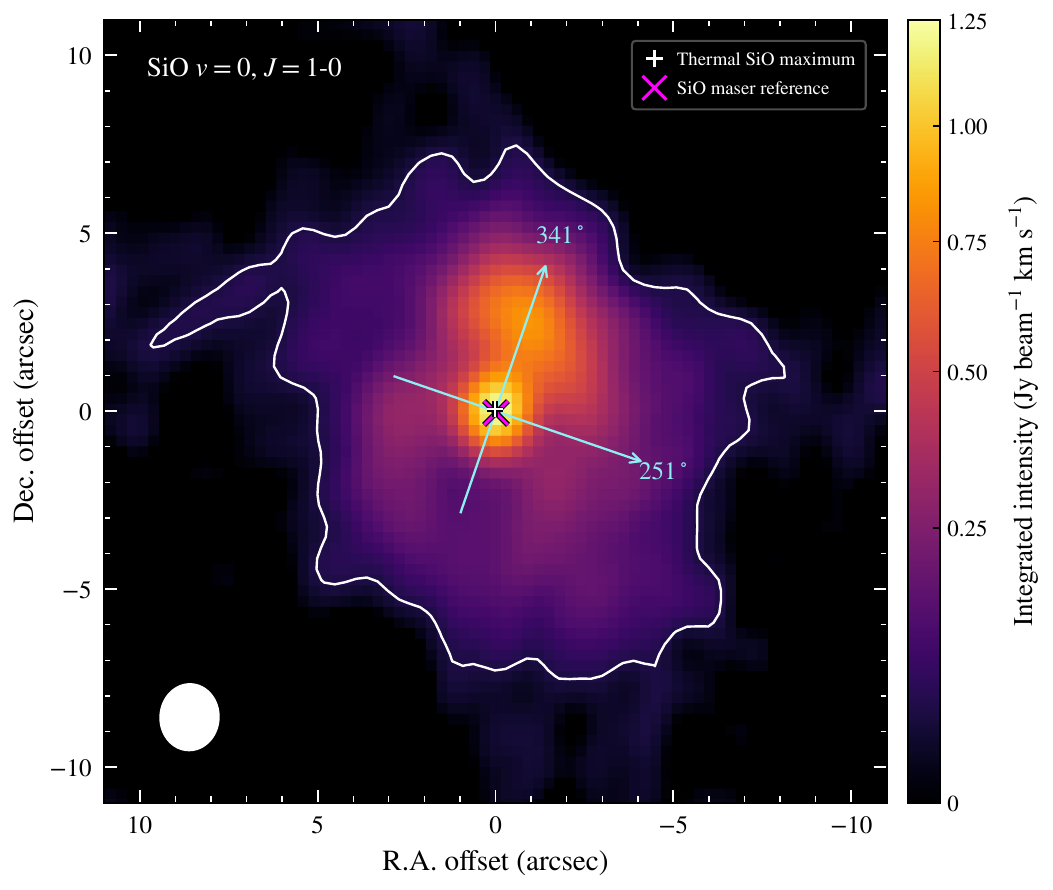}
\caption{Integrated SiO $v=0$, $J=1$--0 emission over $V_{\rm LSR}=25.0$--$52.0~\mathrm{km\,s^{-1}}$ (channels 13--28). Offsets are relative to the VLA phase center, ${\rm RA(J2000)}=19^{\rm h}33^{\rm m}24.244^{\rm s}$, ${\rm Dec(J2000)}=+19^{\circ}56^{\prime}55.63^{\prime\prime}$ (east left, north up). The white contour encloses the principal $3\sigma$ region ($0.0455~\mathrm{Jy\,beam^{-1}\,km\,s^{-1}}$; off-source $\sigma=0.0152~\mathrm{Jy\,beam^{-1}\,km\,s^{-1}}$), spanning approximately $17.8\arcsec\times15.0\arcsec$; disconnected peripheral contours are omitted. The peak intensity is $1.25~\mathrm{Jy\,beam^{-1}\,km\,s^{-1}}$. The white plus marks the thermal SiO peak pixel at approximately ${\rm RA(J2000)}=19^{\rm h}33^{\rm m}24.245^{\rm s}$, ${\rm Dec(J2000)}=+19^{\circ}56^{\prime}55.69^{\prime\prime}$; the magenta cross marks the plotted SiO maser position ${\rm RA(J2000)}=19^{\rm h}33^{\rm m}24.243^{\rm s}$, ${\rm Dec(J2000)}=+19^{\circ}56\arcmin55.59\arcsec$. These markers denote nominal positions rather than error bars. Cyan arrows indicate the positive-offset directions of the PV cuts at P.A.~$=341^{\circ}$ and $251^{\circ}$. The synthesized beam is $1.87\arcsec\times1.66\arcsec$ at P.A.~$=-3.3^{\circ}$.}
\label{SiO-map}
\end{figure}

\begin{figure}[!htbp]
\centering
\includegraphics[width=1\linewidth]{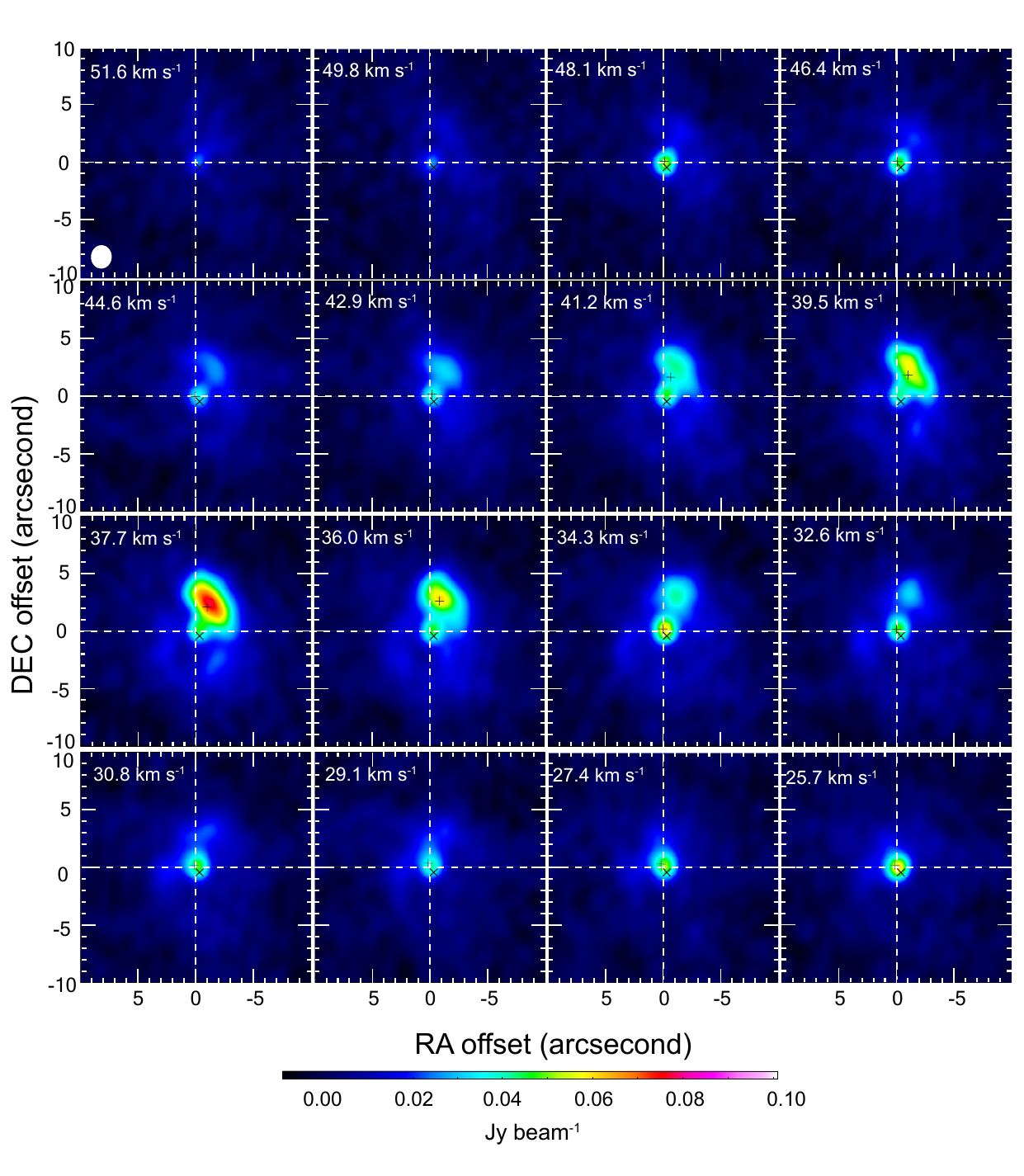}
\caption{Thermal SiO $v=0$, $J=1$--0 channel maps labeled by center velocity (effective channel width $\simeq1.7~\mathrm{km\,s^{-1}}$). Dashed lines mark zero offset from the VLA phase center and the cross marks the SiO maser position. Plus signs show local CASA \texttt{imfit} Gaussian peak positions, except at 49.8 and $51.6~\mathrm{km\,s^{-1}}$, where a stable single-component fit was unavailable. The representative rms is $1.7\times10^{-3}~\mathrm{Jy\,beam^{-1}}$ and the beam is $1.87\arcsec\times1.66\arcsec$ at P.A.~$=-3.3^{\circ}$.}
\label{SiO-channel-map}
\end{figure}

Figures~\ref{SiO-map} and \ref{SiO-channel-map} show the integrated and channel-by-channel distributions of the thermal SiO emission. Unlike Figure~\ref{Narrow_Broad}, which compares peak-referenced velocity groups, Figure~\ref{SiO-map} integrates $V_{\rm LSR}=25.0$--$52.0~\mathrm{km\,s^{-1}}$ to emphasize the robust central component while limiting the contribution of low-S/N wing emission.

The integrated map has a peak of $1.25~\mathrm{Jy\,beam^{-1}\,km\,s^{-1}}$. The standard deviation measured about the mean in the specified off-source region is $\sigma=0.0152~\mathrm{Jy\,beam^{-1}\,km\,s^{-1}}$, distinct from the CASA rms statistic about zero. At the nominal $3\sigma$ level of $0.0455~\mathrm{Jy\,beam^{-1}\,km\,s^{-1}}$, the principal contour enclosing the intensity maximum extends approximately from $\Delta{\rm RA}=-8.1\arcsec$ to $+9.7\arcsec$ and from $\Delta{\rm Dec}=-7.5\arcsec$ to $+7.5\arcsec$, corresponding to extents of $17.8\arcsec$ east--west and $15.0\arcsec$ north--south. These boundaries were measured from a linearly interpolated contour in the image WCS, excluding disconnected peripheral regions. They are threshold-dependent apparent extents rather than intrinsic or beam-deconvolved source sizes.

We chose P.A.~$=341^{\circ}$ to sample the prominent northwestern extension in the present SiO image, approximately aligned with non-spherical structures reported previously \citep{Murakawa_2007,Nakashima_2015,Qiu_2023}. It and the perpendicular P.A.~$=251^{\circ}$ serve as reference directions for the PV diagrams, rather than a uniquely determined physical axis.

The integrated thermal SiO image peaks at approximately ${\rm RA(J2000)}=19^{\rm h}33^{\rm m}24.245^{\rm s}$, ${\rm Dec(J2000)}=+19^{\circ}56^{\prime}55.69^{\prime\prime}$, based on the brightest pixel rather than a centroid fit. Its nominal separation from the representative SiO maser position (Section~\ref{sec:maser_positions}) is about $0.11\arcsec$. This is below the $0.30\arcsec$ pixel sampling and much smaller than the synthesized beam, so the two positions are consistent at the available resolution. The peak-pixel position carries no formal fitting uncertainty.

Figure~\ref{SiO-channel-map} shows channels centered from 25.7 to $51.6~\mathrm{km\,s^{-1}}$. For channels with sufficiently compact emission, we fitted the local brightness peak with a two-dimensional Gaussian using CASA \texttt{imfit}. Reliable fits were obtained for all displayed channels except 49.8 and $51.6~\mathrm{km\,s^{-1}}$, where the emission is detected but too weak or diffuse for a stable single-component fit. The representative rms is $1.7~\mathrm{mJy\,beam^{-1}}$, and the formal positional errors are typically $0.03$--$0.10\arcsec$ per coordinate, excluding systematic effects.

The fitted peaks lie near the maser position at 32.6 and $46.4~\mathrm{km\,s^{-1}}$, with $(\Delta{\rm RA},\Delta{\rm Dec})=(+0.04\arcsec,+0.25\arcsec)$ and $(-0.03\arcsec,+0.09\arcsec)$, respectively. Around the spectral maximum, they shift northwest: $(-0.77\arcsec,+2.67\arcsec)$ at 36.0, $(-0.95\arcsec,+2.08\arcsec)$ at 37.7, $(-0.94\arcsec,+1.86\arcsec)$ at 39.5, and $(-0.70\arcsec,+1.68\arcsec)$ at $41.2~\mathrm{km\,s^{-1}}$. The individual channel peaks therefore change position even though the velocity-integrated maximum remains consistent with the maser position. Faint diffuse features near the noise limit are treated cautiously.

\subsubsection{Position--Velocity Structure}
\label{sec:pv-structure}

\begin{figure}[!htbp]
\centering
\includegraphics[width=1\linewidth]{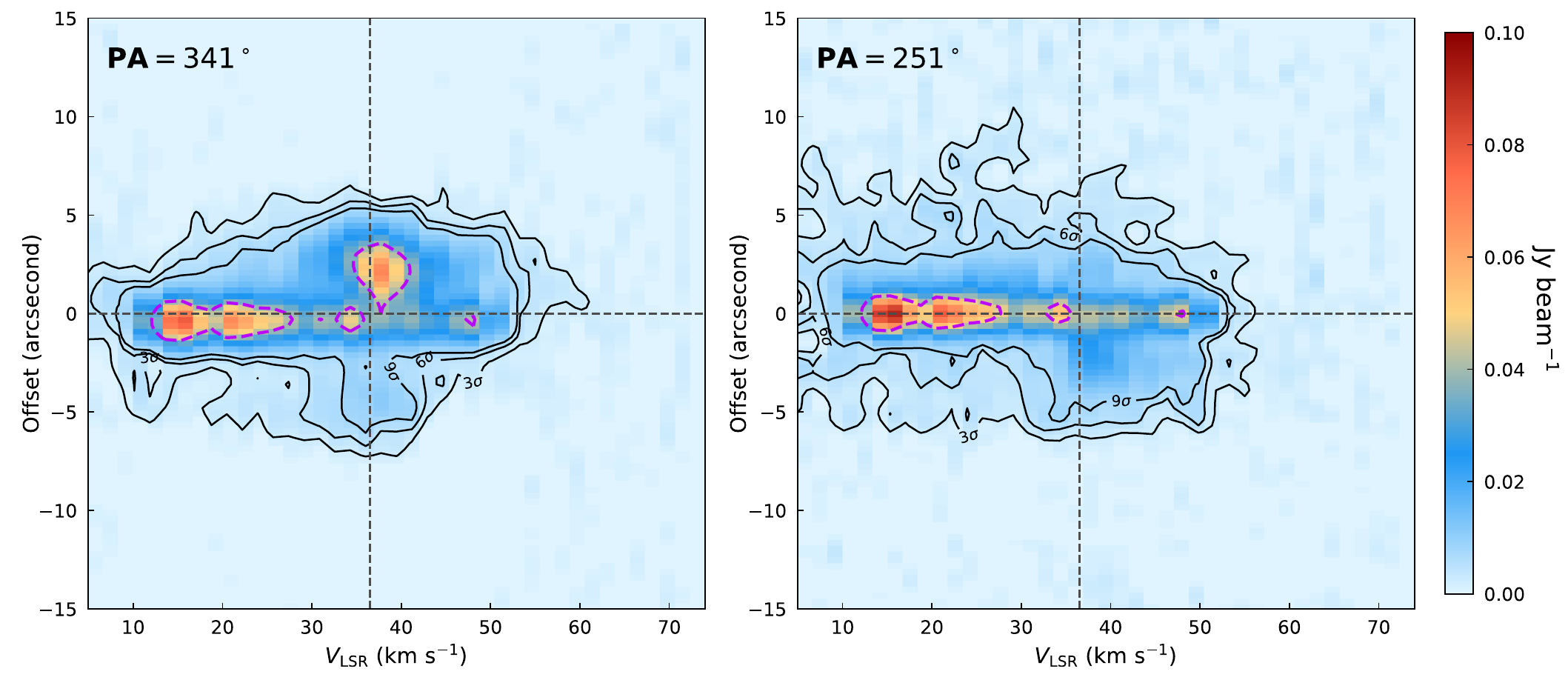}
\caption{Thermal SiO $v=0$, $J=1$--0 PV diagrams along P.A.~$=341^{\circ}$ (left) and $251^{\circ}$ (right), through the VLA phase center. The horizontal axis is $V_{\rm LSR}$ and the vertical axis is offset along the arrows in Figure~\ref{SiO-map}. CASA Viewer PV-line cuts use one synthesized beam of transverse averaging ($1.87\arcsec\times1.66\arcsec$ at P.A.~$=-3.3^{\circ}$), with no additional smoothing. The sampling is $1.73~\mathrm{km\,s^{-1}}$ and $0.30\arcsec$. Dashed lines mark $V_{\rm sys}=36.5~\mathrm{km\,s^{-1}}$ and zero offset. Black contours are at 3, 6, and $9\sigma$ ($\sigma=8.9\times10^{-4}~\mathrm{Jy\,beam^{-1}}$); purple dashed contours trace $0.5I_{\rm pk}$ in each panel.}
\label{PV-map}
\end{figure}

Figure~\ref{PV-map} shows the two PV cuts through the phase center at P.A.~$=341^{\circ}$ and $251^{\circ}$. They sample the velocity-dependent structure along the reference directions defined in Figure~\ref{SiO-map}, at $1.73~\mathrm{km\,s^{-1}}$ in velocity and $0.30\arcsec$ in position.

These PV cuts characterize the observed velocity-dependent morphology; no dynamical-model parameters are derived from them.

The low-level $3\sigma$ contours span several arcseconds in both cuts, but their boundaries depend on the noise and intensity threshold. The securely detected spectrum extends approximately from 5.0 to $55.0~\mathrm{km\,s^{-1}}$; weak PV islands outside this range are excluded from the main emission structure.

The PV-array intensity maxima occur at $V_{\rm LSR}=15.3~\mathrm{km\,s^{-1}}$: $0.086~\mathrm{Jy\,beam^{-1}}$ at offset $-0.30\arcsec$ along P.A.~$=341^{\circ}$, and $0.100~\mathrm{Jy\,beam^{-1}}$ at $0.00\arcsec$ along P.A.~$=251^{\circ}$. These local cut maxima were checked against the PV FITS arrays using radio-definition velocities; they differ from the spatially integrated spectral peak at $37.7~\mathrm{km\,s^{-1}}$.

At the common threshold $I\geq0.5I_{\rm pk}$, the bright emission in the $341^{\circ}$ cut occurs in more than one disconnected region and spans offsets from $-1.2\arcsec$ to $+3.6\arcsec$; the corresponding threshold is $0.043~\mathrm{Jy\,beam^{-1}}$. In the $251^{\circ}$ cut, the threshold is $0.050~\mathrm{Jy\,beam^{-1}}$, and the bright emission spans $-0.6\arcsec$ to $+0.9\arcsec$. Isolated small islands above $3\sigma$ that are not connected to the main ridge are not treated as part of the principal emission structure.

Both cuts show centrally concentrated emission with position-dependent velocity structure. The bright $0.5I_{\rm pk}$ regions differ along the two directions, while the present PV morphology leaves the detailed dynamical geometry open.

\subsection{Comparison with Other Molecular Tracers}
\label{sec:comparison-tracers}

\begin{figure}[!htbp]
\centering
\includegraphics[width=1\linewidth]{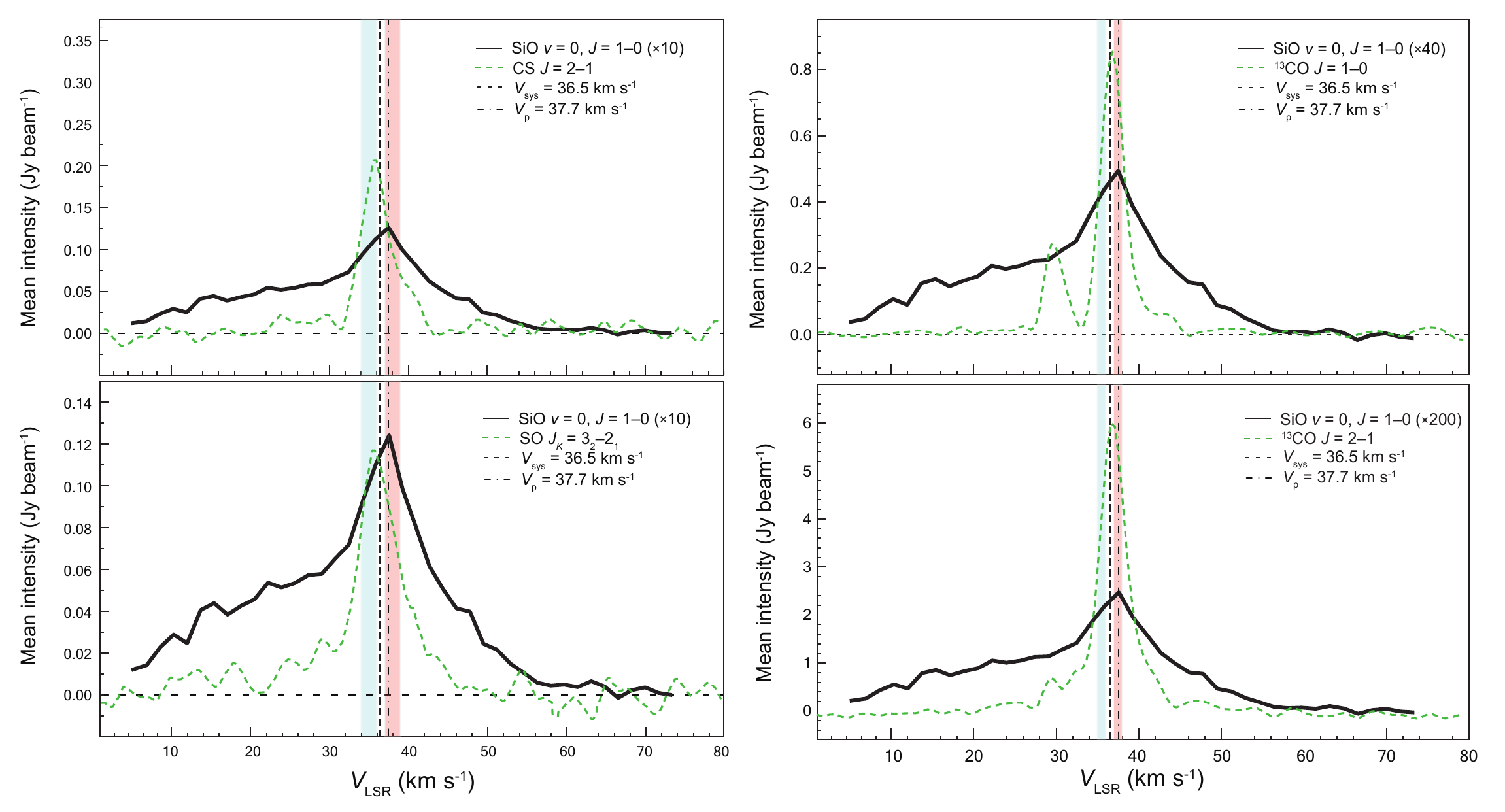}
\caption{Spectra used to define the velocity intervals for Figures~\ref{SiO-CS-SO-map} and \ref{SiO-CO-map}. All are aperture-averaged within a $15\arcsec$-diameter circle centered on the mapping center of \citet{Nakashima_2005}. Black curves show the present VLA SiO $v=0$, $J=1$--0 spectrum; green dashed curves show CS $J=2$--1, SO $J_K=3_2$--$2_1$, $^{13}$CO $J=1$--0, or $^{13}$CO $J=2$--1. The SiO spectrum is multiplied by the factor shown in each panel; comparison spectra are unscaled. Black dashed and dash-dotted lines mark the adopted systemic velocity, $V_{\rm sys}=36.5~\mathrm{km\,s^{-1}}$, and the VLA peak velocity, $V_{\rm p}=37.7~\mathrm{km\,s^{-1}}$, respectively. For CS and SO, shaded bands show $34.0$--$36.0$ and $37.0$--$39.0~\mathrm{km\,s^{-1}}$; for both $^{13}$CO transitions, they show $35.0$--$36.0$ and $37.0$--$38.0~\mathrm{km\,s^{-1}}$, following \citet{Nakashima_2005}. These BIMA-matched intervals differ from the peak-referenced groups in Figure~\ref{Narrow_Broad} and are used for map comparison, not absolute-intensity comparison.}
\label{Spectrum-SiO-CS-SO}
\end{figure}

The velocity selections used here differ from the peak-referenced groups in Figure~\ref{Narrow_Broad}. Figures~\ref{Spectrum-SiO-CS-SO}, \ref{SiO-CS-SO-map}, and \ref{SiO-CO-map} instead use the intervals adopted for the published BIMA CS, SO, and $^{13}$CO maps of \citet{Nakashima_2005}, or the nearest available VLA SiO channels, to enable spatial comparisons on matched or nearly matched velocity bases.

\subsubsection{Comparison with CS and SO}

The left panels of Figure~\ref{Spectrum-SiO-CS-SO} show aperture-averaged SiO $v=0$, $J=1$--0, CS $J=2$--1, and SO $J_K=3_2$--$2_1$ spectra extracted within a $15\arcsec$-diameter aperture centered on the mapping center of \citet{Nakashima_2005}. The shaded intervals, $V_{\rm LSR}=34.0$--$36.0$ and $37.0$--$39.0~\mathrm{km\,s^{-1}}$, reproduce those of the BIMA narrow-component maps and define the map comparison. Because the transitions, data sets, angular resolutions, and sensitivities differ, the spectra are not used for absolute-intensity comparisons. CS and SO are concentrated near the systemic velocity, whereas the SiO profile is broader and more asymmetric, with its peak in the higher-velocity comparison interval.

\begin{figure}[!htbp]
\centering
\includegraphics[width=1\linewidth]{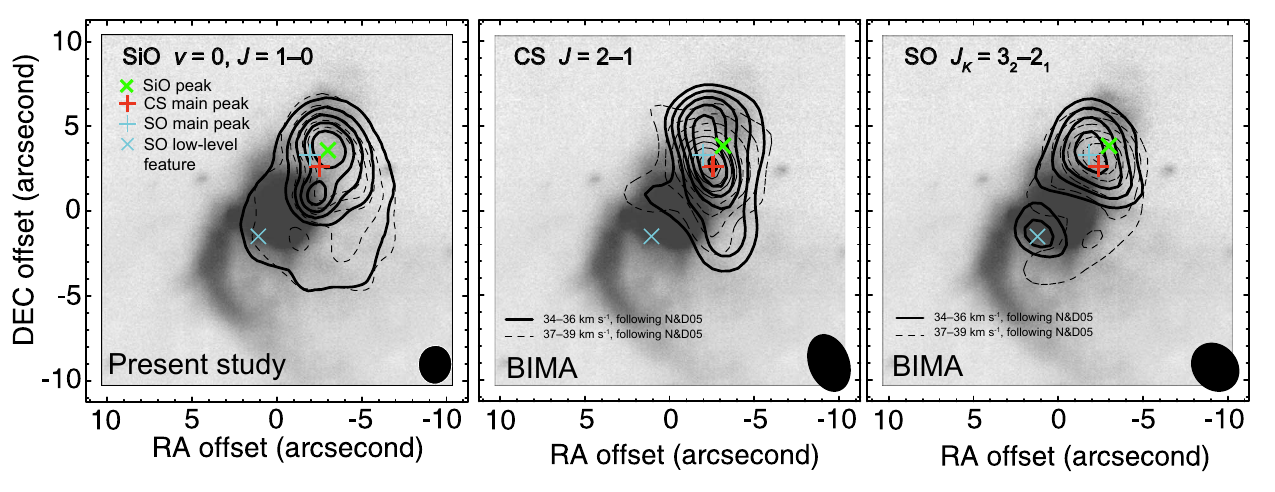}
\caption{Selected-velocity SiO $v=0$, $J=1$--0 (left), CS $J=2$--1 (middle), and SO $J_K=3_2$--$2_1$ (right) maps overlaid on a near-infrared $JHK$ composite. The CS and SO maps are from \citet{Nakashima_2005}. Solid and dashed contours correspond to $34.0$--$36.0$ and $37.0$--$39.0~\mathrm{km\,s^{-1}}$, respectively. For SiO, the solid contours integrate the 34.3 and $36.0~\mathrm{km\,s^{-1}}$ channels, and the dashed contours integrate the finite width of the $37.7~\mathrm{km\,s^{-1}}$ channel. The lowest contour is $5\sigma$. SiO contours increase by $4\sigma$, with rms values of $6.32\times10^{-3}$ and $3.67\times10^{-3}~\mathrm{Jy\,beam^{-1}\,km\,s^{-1}}$ for the solid and dashed maps. CS and SO contours increase by $2\sigma$, with rms values of $3.33\times10^{-2}$ and $3.00\times10^{-2}~\mathrm{Jy\,beam^{-1}\,km\,s^{-1}}$, respectively. The SiO map has been transformed to the offset system of the BIMA maps, whose origin is the IRAS position used by \citet{Nakashima_2005}. The synthesized beams are $1.87\arcsec\times1.66\arcsec$ at ${\rm P.A.}=-3.3^{\circ}$ for SiO, $3.51\arcsec\times2.41\arcsec$ at $20.3^{\circ}$ for CS, and $3.09\arcsec\times2.64\arcsec$ at $41.9^{\circ}$ for SO. The green cross, red plus sign, blue plus sign, and blue cross mark the SiO peak, CS main peak, SO main peak, and SO low-level feature in Table~\ref{tab:sio-cs-so-comparison}, respectively.}
\label{SiO-CS-SO-map}
\end{figure}

For the VLA SiO map in Figure~\ref{SiO-CS-SO-map}, the lower-velocity image integrates the channels centered at 34.3 and $36.0~\mathrm{km\,s^{-1}}$, and the higher-velocity image integrates the finite width of the single channel centered at $37.7~\mathrm{km\,s^{-1}}$. The SiO, CS, and SO contours are overlaid on the same near-infrared $JHK$ composite and expressed in the common offset coordinate system whose origin is the IRAS position used by \citet{Nakashima_2005}.

Table~\ref{tab:sio-cs-so-comparison} gives the peak positions and reference extents in Figure~\ref{SiO-CS-SO-map}. The SiO--CS and SiO--SO peak separations are about $1.0\arcsec$ and $1.1\arcsec$, respectively, comparable to or smaller than the synthesized beams.

\begin{table}[!htbp]
\centering
\caption{Peak Positions and Reference Spatial Extents of the SiO, CS, and SO Emission in Figure~\ref{SiO-CS-SO-map}.}
\label{tab:sio-cs-so-comparison}
\begin{tabular}{lcccc}
\hline
Line/feature
& Peak $\Delta{\rm RA}$
& Peak $\Delta{\rm Dec}$
& Offset from SiO peak
& Extent in $\Delta{\rm RA}\times\Delta{\rm Dec}$ \\
& ($\arcsec$) & ($\arcsec$) & ($\arcsec$) & ($\arcsec\times\arcsec$) \\
\hline
SiO $v=0$, $J=1$--0 & $-3.0$ & $+3.6$ & 0.0 & $9.2\times11.9$ \\
CS $J=2$--1 & $-2.6$ & $+2.7$ & $\sim1.0$ & $8.9\times11.1$ \\
SO $J_K=3_2$--$2_1$ main peak & $-2.0$ & $+3.2$ & $\sim1.1$ & $7.9\times10.8$ \\
SO low-level feature & $+1.1$ & $-1.3$ & $\sim6.4$ & -- \\
\hline
\end{tabular}

\vspace{1mm}
\begin{minipage}{0.95\linewidth}
\footnotesize
Notes. Offsets share the IRAS-centered coordinate system of Figure~\ref{SiO-CS-SO-map} \citep{Nakashima_2005}. Peak positions refer to the strongest peaks in the solid/dashed contours; for CS and SO these represent $V_{\rm LSR}=34.0$--$36.0$ and $37.0$--$39.0~\mathrm{km\,s^{-1}}$, and for SiO the VLA channels centered at 34.3 and 36.0, and $37.7~\mathrm{km\,s^{-1}}$. Extents are unions of the lowest ($5\sigma$) contours along R.A. and declination, rather than deconvolved source sizes. The weak SO feature is listed for reference only.
\end{minipage}
\end{table}

The principal SiO, CS, and SO peaks fall within the same northwestern concentration. Contour differences partly reflect unequal beams, noise levels, and map sensitivities. The low-level SO feature at $(+1.1\arcsec,-1.3\arcsec)$, about $6.4\arcsec$ from the SiO peak, is retained as a descriptive feature rather than a distinct physical component.

\subsubsection{Comparison with $^{13}$CO}

A comparison with CO emission is useful because CO is the most widely used tracer of bulk molecular gas \citep[e.g.,][]{Bolatto_2013}, whereas SiO is more selectively enhanced under particular chemical and dynamical conditions. CO therefore provides a reference for the overall spatial distribution and kinematics of the molecular material surrounding I19312. However, \citet{Nakashima_2005} showed that the $^{12}$CO emission toward I19312 is strongly affected by optical-depth effects. Consequently, the observed $^{12}$CO brightness distribution and line profiles do not straightforwardly represent the full distribution and motion of the molecular gas. We therefore use the less optically thick $^{13}$CO $J=1$--0 and $J=2$--1 lines as the principal CO tracers for comparison with the SiO emission, although the $^{13}$CO emission is not necessarily completely optically thin.

The right panels of Figure~\ref{Spectrum-SiO-CS-SO} show the velocity selections for the SiO--$^{13}$CO comparison. Following Figure~7 of \citet{Nakashima_2005}, the BIMA maps use $V_{\rm LSR}=35.0$--$36.0$ and $37.0$--$38.0~\mathrm{km\,s^{-1}}$. The nearest VLA SiO channels are centered at 36.0 and $37.7~\mathrm{km\,s^{-1}}$, and each SiO image includes the finite width of the selected channel. These spectra define the comparison intervals but are not used for absolute-intensity comparisons.

\begin{figure}[!htbp]
\centering
\includegraphics[width=0.97\linewidth]{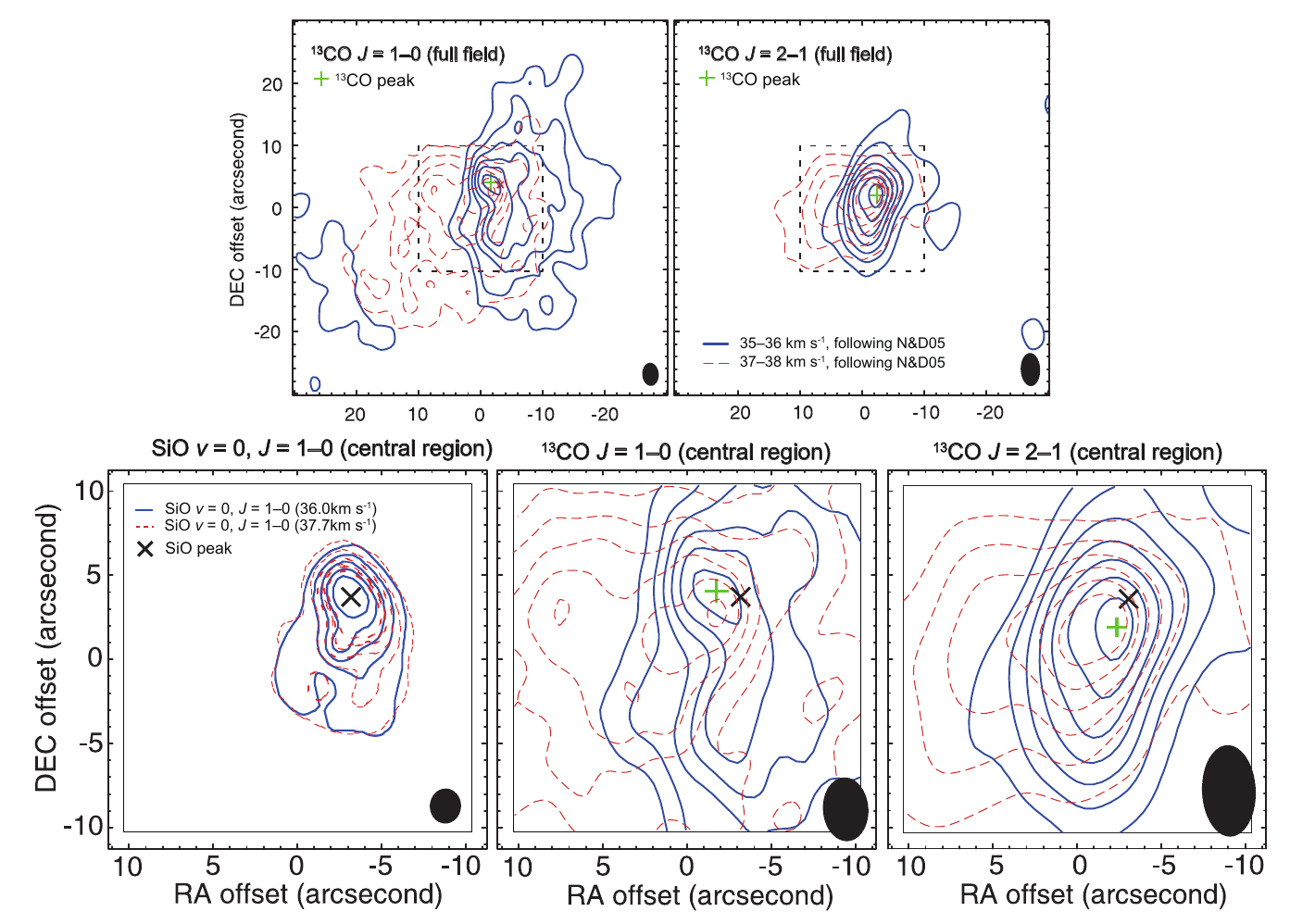}
\caption{Present VLA SiO and published BIMA $^{13}$CO maps \citep{Nakashima_2005} at selected velocities. Upper panels: full-field $^{13}$CO $J=1$--0 and $J=2$--1; dashed boxes indicate the lower-panel enlargements. Lower panels: SiO $v=0$, $J=1$--0, $^{13}$CO $J=1$--0, and $^{13}$CO $J=2$--1, in the same IRAS-centered offset system. Blue solid/red dashed contours represent $^{13}$CO intervals $35.0$--$36.0$/$37.0$--$38.0~\mathrm{km\,s^{-1}}$ and SiO channels centered at 36.0/$37.7~\mathrm{km\,s^{-1}}$, respectively. Contours start at $5\sigma$. Intervals are $4\sigma$ for SiO (rms $3.55\times10^{-3}$/$3.67\times10^{-3}~\mathrm{Jy\,beam^{-1}\,km\,s^{-1}}$), $5\sigma$ for $^{13}$CO $J=1$--0 (rms $3.51\times10^{-2}$), and $10\sigma$ for $J=2$--1 (rms $1.59\times10^{-1}$ in the same units). Black crosses and green plus signs mark SiO and $^{13}$CO peaks. Beams are $1.87\arcsec\times1.66\arcsec$ at P.A.~$=-3.3^{\circ}$ (SiO), $3.71\arcsec\times2.64\arcsec$ at $4.0^{\circ}$ ($^{13}$CO $J=1$--0), and $5.33\arcsec\times3.12\arcsec$ at $2.3^{\circ}$ ($^{13}$CO $J=2$--1). The panels compare the detected morphology at different resolutions and sensitivities.}
\label{SiO-CO-map}
\end{figure}

Figure~\ref{SiO-CO-map} compares the selected SiO emission with the full-field and central BIMA $^{13}$CO $J=1$--0 and $J=2$--1 maps. The SiO and $^{13}$CO data are shown in separate panels, rather than overlaid, but use the same offset coordinate system based on the IRAS position adopted by \citet{Nakashima_2005}. The reference extents in Table~\ref{tab:sio-13co-comparison} were measured from the union of the lowest blue and red contours. For SiO, the measurement used the lower-left central panel; for $^{13}$CO, it used the full-field upper panels. The listed values are therefore descriptive reference extents of the detected contours in the corresponding panels, rather than intrinsic source sizes.

At the adopted $5\sigma$ thresholds, the SiO reference extent is $8.8\arcsec\times11.8\arcsec$, compared with $52.2\arcsec\times48.2\arcsec$ for $^{13}$CO $J=1$--0 and $30.1\arcsec\times27.5\arcsec$ for $J=2$--1 (Table~\ref{tab:sio-13co-comparison}). These observed contour extents show a substantially broader detected $^{13}$CO distribution; their ratios are descriptive rather than intrinsic source-size ratios.

\begin{table}[!htbp]
\centering
\caption{Peak Positions and Reference Spatial Extents of the SiO and $^{13}$CO Emission in Figure~\ref{SiO-CO-map}.}
\label{tab:sio-13co-comparison}
\begin{tabular}{lcccc}
\hline
Line/transition
& Peak $\Delta{\rm RA}$
& Peak $\Delta{\rm Dec}$
& Offset from SiO peak
& Extent in $\Delta{\rm RA}\times\Delta{\rm Dec}$ \\
& ($\arcsec$) & ($\arcsec$) & ($\arcsec$) & ($\arcsec\times\arcsec$) \\
\hline
SiO $v=0$, $J=1$--0 & $-3.1$ & $+3.9$ & 0.0 & $8.8\times11.8$ \\
$^{13}$CO $J=1$--0 & $-1.9$ & $+4.0$ & $\sim1.2$ & $52.2\times48.2$ \\
$^{13}$CO $J=2$--1 & $-2.4$ & $+2.0$ & $\sim2.0$ & $30.1\times27.5$ \\
\hline
\end{tabular}

\vspace{1mm}
\begin{minipage}{0.95\linewidth}
\footnotesize
Notes. Offsets use the IRAS-centered frame of Figure~\ref{SiO-CO-map} \citep{Nakashima_2005}. The SiO maps use channels centered at 36.0 and $37.7~\mathrm{km\,s^{-1}}$, whereas the $^{13}$CO maps integrate $35.0$--$36.0$ and $37.0$--$38.0~\mathrm{km\,s^{-1}}$. Extents are unions of the $5\sigma$ contours, measured in the lower-left central panel for SiO and the full-field upper panels for $^{13}$CO. Differences in sensitivity, beam size, and recoverable angular scale mean that these extents describe detected emission rather than intrinsic physical sizes; the SiO selection also differs from that in Table~\ref{tab:sio-cs-so-comparison}.
\end{minipage}
\end{table}

The SiO peak at $(-3.1\arcsec,+3.9\arcsec)$ is separated from the $^{13}$CO $J=1$--0 and $J=2$--1 peaks by about $1.2\arcsec$ and $2.0\arcsec$, respectively (Table~\ref{tab:sio-13co-comparison}). These separations are comparable to or smaller than the corresponding beams.

The outer $^{13}$CO contours occur at the lowest plotted levels and are described as low-level extended emission rather than as separate physical structures. \citet{Nakashima_2005} reported that the BIMA line profiles were broadly similar to the corresponding single-dish profiles and that approximately 70\% of the single-dish flux was recovered overall. This suggests that the extended $^{13}$CO morphology is unlikely to be produced solely by severe spatial filtering, although some flux may still be resolved out.

The VLA SiO and BIMA $^{13}$CO maps have different $uv$ coverage, recoverable angular scales, beams, and sensitivities. Thus, the extent comparison is restricted to the observed contours: SiO is more centrally concentrated at the adopted levels, while faint or spatially filtered SiO emission may extend farther.

\section{Discussion}
\label{sec:discussion}

\subsection{Astrometric Significance of the SiO Maser Position}
\label{sec:discussion_maser}

The new absolute SiO maser position provides a common spatial reference for the compact masing zone, the thermal SiO distribution, and earlier H$_2$O astrometry. Excited SiO masers selectively trace gas with suitable pumping and velocity-coherence conditions, whereas the thermal $v=0$ emission samples a more extended SiO-bearing component \citep{Gray_2009,Bujarrabal_1986}. The VLA position therefore connects these observables on an absolute coordinate frame, complementing the relative maser spot distributions measured by earlier VLBI observations.

At the H$_2$O parallax distance of $D=3.80^{+0.83}_{-0.58}$~kpc \citep{2011PASJ...63...81I}, $1\arcsec$ corresponds to $3.8\times10^3$~AU. The maser restoring beam of approximately $1.4\arcsec\times1.2\arcsec$ subtends $(5.3\times4.6)\times10^3$~AU, while the $0.04\arcsec$ maser pixels sample about 150~AU. An absolute accuracy scale of order $0.1\arcsec$ corresponds to 380~AU; the nominal $0.011\arcsec$ separation of the principal $v=1$ and $v=2$ fits corresponds to 42~AU but is statistically insignificant (Section~\ref{sec:maser_positions}). The internal milliarcsecond-scale maser structure requires VLBI resolution. All quoted physical scales depend linearly on the distance.

The SiO maser position and the maximum-intensity pixel of the velocity-integrated thermal SiO map agree within the VLA resolution (Figure~\ref{SiO-map}). Their nominal $0.11\arcsec$ separation is smaller than the $0.30\arcsec$ thermal-image sampling and the synthesized beam. The positional agreement locates both tracers in the same central molecular concentration at the available resolution, while the different excitation requirements of masing and thermal SiO imply that the emitting gas need not coincide on smaller physical scales \citep{Gray_2009}. Individual thermal SiO channels also peak at different positions (Figure~\ref{SiO-channel-map}).

The newly determined SiO maser position can also be compared with previous H$_2$O maser astrometry. \citet{2011PASJ...63...81I} measured the annual parallax and secular motion of the H$_2$O masers with VERA. Their astrometric monitoring mainly traced the lower-velocity, blueshifted H$_2$O maser cluster at $V_{\rm LSR}\simeq13$--$20~\mathrm{km\,s^{-1}}$, whereas the higher-velocity cluster at $V_{\rm LSR}\simeq49$--$51~\mathrm{km\,s^{-1}}$ was too weak for continuous VERA astrometry. They adopted the delay-tracking center
$\alpha_{\rm J2000}=19^{\rm h}33^{\rm m}24.243^{\rm s}$ and
$\delta_{\rm J2000}=+19^{\circ}56^{\prime}55.65^{\prime\prime}$.
Their weighted-mean H$_2$O maser position at epoch J2000.0 is offset from this center by
$(X_0,Y_0)=(20.8,52.7)$ mas. Using their fitted secular motion,
$X(t)=X_0-2.61(t-2000.0)$ and $Y(t)=Y_0-6.73(t-2000.0)$ mas,
and adopting the mean epoch of the present VLA observations, $t\simeq2017.334$, this position is propagated to approximately
$(X,Y)=(-24.4,-64.0)$ mas relative to the same delay-tracking center, neglecting the sub-mas annual-parallax term. This corresponds to an absolute position of approximately
${\rm RA(J2000)}=19^{\rm h}33^{\rm m}24.2413^{\rm s}$ and
${\rm Dec(J2000)}=+19^{\circ}56^{\prime}55.586^{\prime\prime}$.
The proper-motion-corrected VERA H$_2$O maser position is therefore nominally separated from the present SiO maser position by only about $0.025\arcsec$, or about $95$ AU at $D=3.80$ kpc. This separation is smaller than the estimated order-$0.1\arcsec$ absolute astrometric accuracy scale of the present VLA data and indicates that the compact SiO maser source and the VERA H$_2$O maser cluster are located in the same subarcsecond central region, rather than in unrelated parts of the extended molecular environment. However, the VERA position represents the fitted motion of H$_2$O maser spots and should not be interpreted as the position of the central star itself. The H$_2$O maser emission may trace an outflow component, and individual maser spots are time-variable.

The MERLIN H$_2$O position reported by \citet{Nakashima_2011} should be treated separately. They gave
${\rm RA(J2000)}=19^{\rm h}33^{\rm m}24.355^{\rm s}$ and
${\rm Dec(J2000)}=+19^{\circ}56^{\prime}55.701^{\prime\prime}$
for the blueshifted H$_2$O component observed in 2002. If taken at face value, this position is offset from the present SiO maser position by about $1.6\arcsec$, corresponding to approximately $6\times10^{3}$ AU at $D=3.80$ kpc. This offset is much larger than both the proper-motion-corrected VERA--SiO separation and the mas-scale H$_2$O blue/red separation reported from the VLBA data, and it cannot be explained by the measured secular motion alone. We therefore do not use the MERLIN coordinate as a quantitative measure of a physical displacement between the H$_2$O and SiO maser regions. The difference may reflect different observing epochs, astrometric registrations, systematic uncertainties, or the sampling of different H$_2$O maser components. The robust conclusion from the present comparison is instead that the phase-referenced VERA H$_2$O astrometry, after proper-motion correction, places the H$_2$O maser system within the present VLA astrometric uncertainty of the compact SiO maser source.

These astrometric comparisons are relevant to the bipolar-flow interpretation proposed by \citet{Nakashima_2011}. They found that the red- and blueshifted H$_2$O maser components are separated by about $10.9$ mas and argued that their spatial and velocity structure is more consistent with a bipolar flow than with Keplerian rotation. At $D=3.80$ kpc, this angular separation corresponds to only about $41$ AU. They also reported a tentative blueshifted SiO $v=2$ component whose relative position with respect to the redshifted SiO component may approximately coincide with the blue/red separation of the H$_2$O maser components. Thus, the earlier VLBI data suggested that the H$_2$O and SiO masers might trace related structures within the same compact outflow or maser system, although the blueshifted SiO detection was tentative. These mas-scale structures are more than two orders of magnitude smaller than the several-thousand-AU scale of the present VLA beam. Therefore, even if the mas-scale SiO/H$_2$O bipolar structure suggested by \citet{Nakashima_2011} is real, it cannot be spatially resolved by the present VLA D-configuration observations. The present data neither confirm nor rule out the detailed mas-scale bipolar-flow geometry. Nevertheless, the close astrometric agreement between the present SiO maser position and the proper-motion-corrected VERA H$_2$O maser position supports, although does not prove, the view that the SiO and H$_2$O masers are physically related components of a compact central or outflow system.

The new coordinate also permits a direct comparison with the 1.27~mm SMA continuum structure reported by \citet{Gong_2026}. Their figures adopted an SiO maser position of ${\rm RA(J2000)}=19^{\rm h}33^{\rm m}24.245^{\rm s}$ and ${\rm Dec(J2000)}=+19^{\circ}56^{\prime}55.689^{\prime\prime}$, taken from \citet{Nakashima_2011}. This coordinate is separated from the present VLA position by only about $0.11\arcsec$, comparable to the estimated order-$0.1\arcsec$ absolute astrometric accuracy scale. The dominant 1.27~mm continuum core MM1 identified by \citet{Gong_2026} peaks at ${\rm RA(J2000)}=19^{\rm h}33^{\rm m}24.246^{\rm s}$ and ${\rm Dec(J2000)}=+19^{\circ}56^{\prime}57.20^{\prime\prime}$, approximately $1.6\arcsec$ almost due north of the present SiO maser position. The SiO maser therefore lies within the same central region as MM1 on the several-arcsecond scale of the SMA data, but is not coincident with its continuum maximum. \citet{Gong_2026} further noted that the near-infrared source associated with the SiO maser lies closer than the MM1 continuum peak to the centroid of the overlapping high-velocity CO lobes. This relationship makes the new VLA coordinate useful for future multi-wavelength registration, but the available angular resolutions and astrometric registrations do not yet justify identifying the SiO maser position with the exact dynamical center of the outflow.

Together, these comparisons establish the utility of the absolute SiO maser coordinate for registering thermal SiO, H$_2$O masers, and continuum structure across wavelengths. They place the compact maser source within the central molecular region while leaving the internal milliarcsecond-scale maser geometry to future VLBI work.

\subsection{Morphology and Kinematics of the Thermal SiO Emission}
\label{sec:discussion_thermal}

The thermal SiO $v=0$, $J=1$--0 emission is centrally concentrated but varies in position and shape with velocity (Figures~\ref{Narrow_Broad}, \ref{SiO-map}, and \ref{SiO-channel-map}). The brightest channels peak $1$--$3\arcsec$ northwest of the maser source, while several other channels peak near it. Consequently, the integrated map combines spatially distinct contributions across the line profile.

This velocity-dependent structure suggests departures from the simplest spatially uniform, spherically symmetric expansion picture, although a spherical component may still contribute. Possible causes include asymmetric gas motions, spatial changes in SiO abundance or excitation, and localized shock processing, which can enhance gas-phase SiO by releasing Si-bearing material from grains \citep{Schilke_1997}. One observed thermal transition provides insufficient information to distinguish these effects quantitatively.

The PV diagrams (Figure~\ref{PV-map}) provide a complementary view along two reference directions, showing velocity-dependent spatial structure. Their low-level boundaries depend on the noise, intensity threshold, and transverse averaging width, and the lower-velocity spectral boundary truncates the observed wing. A specific rotation, disk, or bipolar-flow model consequently requires higher-resolution data and explicit kinematic fitting.

The SMA data of \citet{Gong_2026} independently reveal asymmetric molecular emission in the central few arcseconds: the peaks of SiO $J=5$--4, SO$_2$, SO, and H$_2$CO lie about $1\arcsec$ northwest of the 1.27~mm continuum peak, while several tracers exhibit a southeastward elongation near P.A.~$=135^{\circ}$. The present SiO $J=1$--0 channel peaks lie $1$--$3\arcsec$ northwest of the maser position, while the MM1 continuum peak lies approximately $1.6\arcsec$ north of it. Both studies therefore reveal non-uniform molecular structure near the central source, but their angular resolutions, transitions, and velocity coverage differ. In particular, the detected SiO range of approximately $5$--$55~\mathrm{km\,s^{-1}}$ misses most of the extreme CO-wing intervals ($-40$--$0$ and $60$--$100~\mathrm{km\,s^{-1}}$) examined by \citet{Gong_2026}; our P.A.~$=341^{\circ}$ reference cut is also distinct from their approximately $135^{\circ}$ elongation. The present SiO maps thus provide a complementary morphological constraint rather than an independent detection of the high-velocity CO outflow.

\begin{figure}[!htbp]
    \centering
    \includegraphics[width=0.7\linewidth]{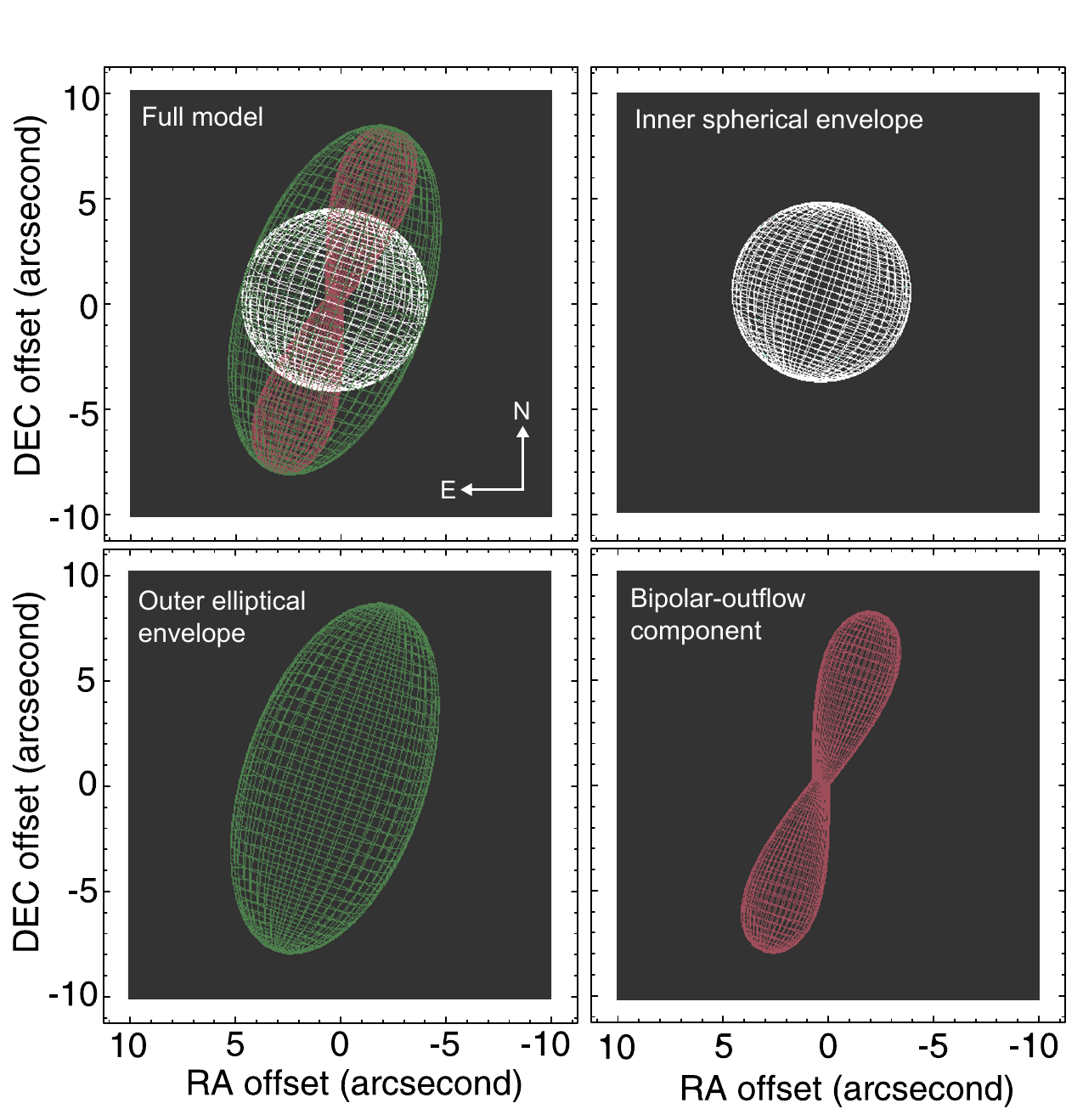}
\caption{Projected SHAPE mesh geometry rendered here using the morpho-kinematic model parameters of \citet{Qiu_2023} and SHAPE \citep{Steffen_2011}. Panels show the full model and the inner spherical (white), outer elliptical (green), and bipolar-outflow (red) components. The view is common to all panels, with north up, east left, and the origin at the model center, registered to the VLA phase center in Figures~\ref{Large-range} and \ref{Same-range-SiO}. The SHAPE internal position-angle parameter of $+37^\circ$ corresponds to a projected astronomical symmetry axis at P.A.~$=323^\circ$ (or $143^\circ$ for an unoriented axis).}
    \label{Model-components}
\end{figure}

\begin{figure}[!htbp]
    \centering
    \includegraphics[width=0.7\linewidth]{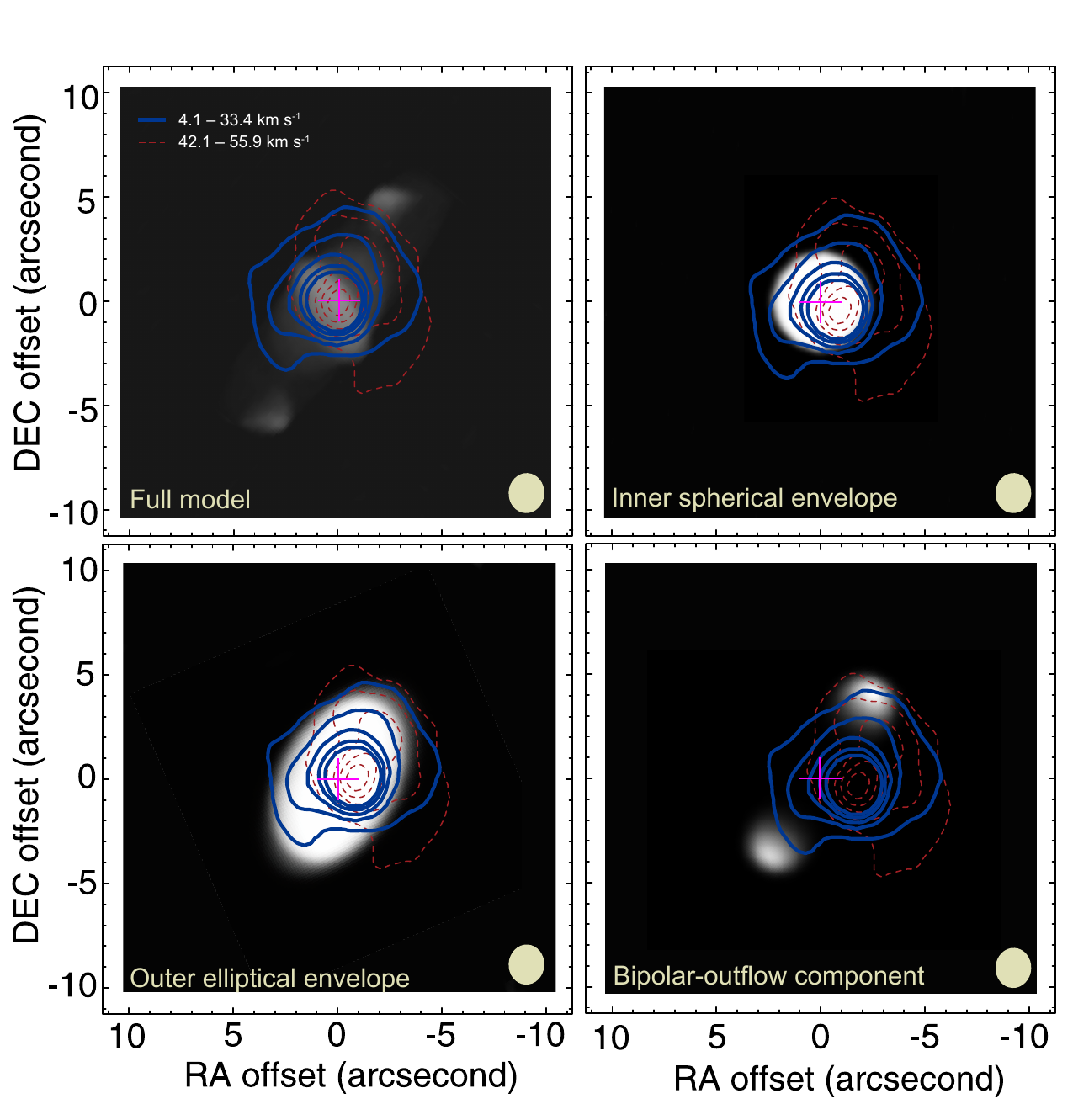}
\caption{Observed thermal SiO $v=0$, $J=1$--0 broad-wing contours over projected SHAPE templates computed here from the model of \citet{Qiu_2023}. Blue solid and red dashed contours represent $V_{\rm LSR}=4.1$--$33.4$ and $42.1$--$55.9~\mathrm{km\,s^{-1}}$, respectively, starting at $5\sigma$ in steps of $4\sigma$ (rms $2.68\times10^{-2}$ and $1.34\times10^{-2}~\mathrm{Jy\,beam^{-1}\,km\,s^{-1}}$). Panels show the full model and its three components (Figure~\ref{Model-components}). The common origin (cross) registers the model center with the VLA phase center. Templates assume uniform emissivity within each component and preserve their relative weights from the SHAPE model file; the full model was rendered with all components enabled. Each template is convolved with the SiO beam ($1.87\arcsec\times1.66\arcsec$ at P.A.~$=-3.3^\circ$) and displayed on one common arbitrary intensity scale. They are geometric projections, not velocity-selected SiO radiative-transfer predictions.}
    \label{Large-range}
\end{figure}

\begin{figure}[!htbp]
    \centering
    \includegraphics[width=0.7\linewidth]{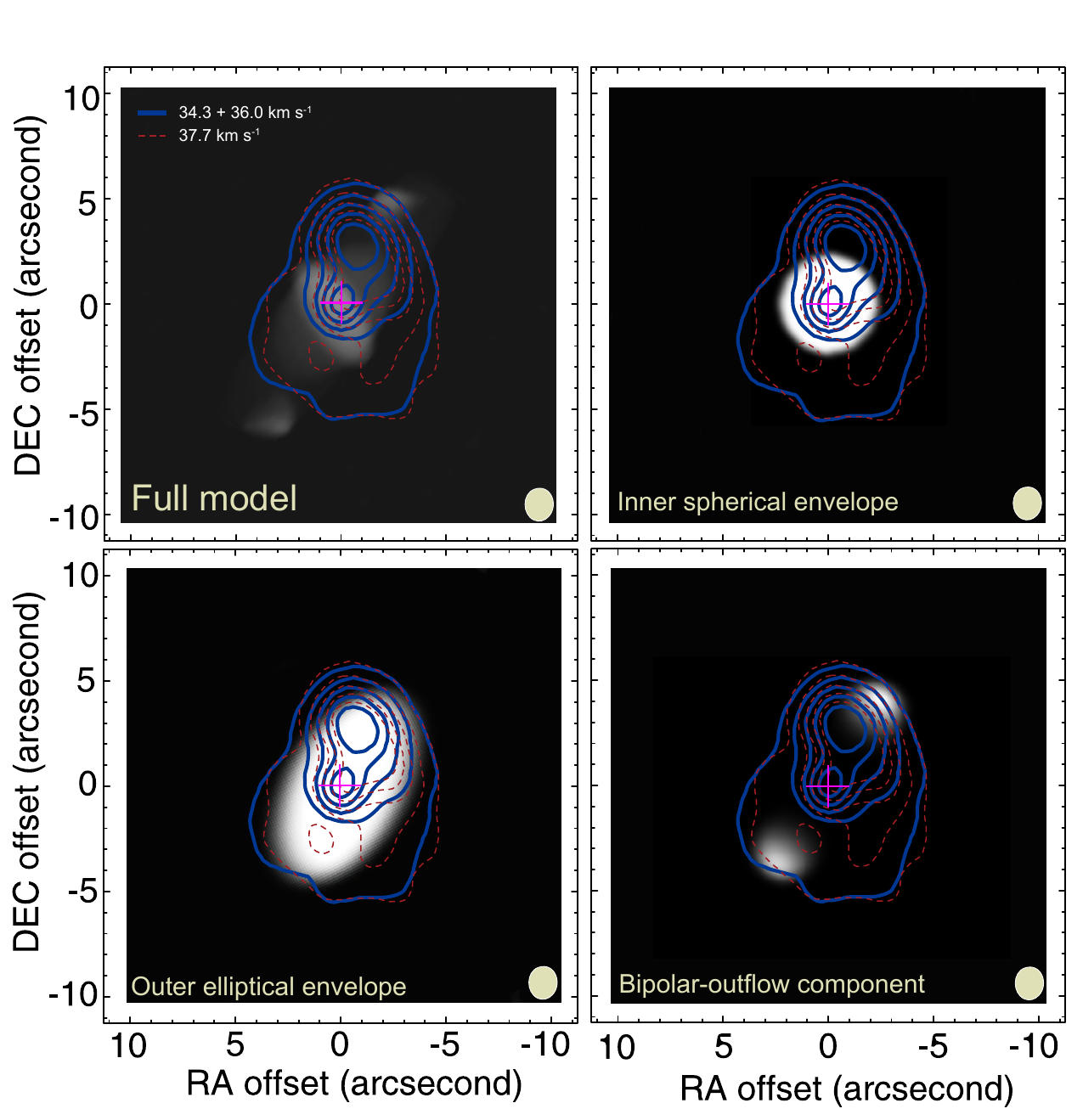}
\caption{Observed narrow-velocity SiO $v=0$, $J=1$--0 contours over the same projected SHAPE templates, with the beam, registration, and common grayscale normalization as in Figure~\ref{Large-range}. Blue solid contours integrate the channels centered at 34.3 and $36.0~\mathrm{km\,s^{-1}}$; red dashed contours represent the $37.7~\mathrm{km\,s^{-1}}$ channel (effective width $1.73~\mathrm{km\,s^{-1}}$). Contours begin at $5\sigma$ and rise by $4\sigma$ (rms $6.32\times10^{-3}$ and $3.67\times10^{-3}~\mathrm{Jy\,beam^{-1}\,km\,s^{-1}}$, respectively). The observed maps have different numbers of integrated channels; only the SiO contours are velocity-selected, while the grayscale models are geometric projections. The cross marks the shared zero-offset origin.}
    \label{Same-range-SiO}
\end{figure}

The morpho-kinematic model of \citet{Qiu_2023} consists of inner spherical and outer elliptical envelopes plus a bipolar-outflow component. We generated new projected SHAPE visualizations with their model parameters (Figure~\ref{Model-components}; \citealt{Steffen_2011}). In Figures~\ref{Large-range} and \ref{Same-range-SiO}, the observed SiO contours overlap several projected components near the model center, particularly the inner envelope, inner part of the outer envelope, and outflow base. This comparison provides a geometric reference, but overlapping templates alone cannot identify which component emits the detected SiO.

The grayscale SHAPE images in Figures~\ref{Large-range} and \ref{Same-range-SiO} are geometric projections based on \citet{Qiu_2023}, not predictions from SiO radiative transfer. Their uniform-emissivity prescription omits excitation, abundance variations, and optical-depth effects. The observed overlap is compatible with a multi-component geometry but neither validates that model nor assigns SiO to a particular component. The HCN/SiO chemical differentiation discussed by \citet{Qiu_2023} likewise remains a result interpreted from their study, rather than one tested by the present single-transition SiO data.

The central result from these comparisons is a non-uniform, velocity-dependent SiO distribution. Its three-dimensional motions and the relative roles of excitation, chemistry, and shocks remain open to quantitative modeling.

\subsection{Compact SiO Emission within the Larger-Scale Molecular Environment}
\label{sec:discussion_environment}

The present VLA SiO maps and the BIMA CS and SO maps published by \citet{Nakashima_2005} place the main brightness peaks within the same northwestern molecular concentration (Figure~\ref{SiO-CS-SO-map}; Table~\ref{tab:sio-cs-so-comparison}). Their peak separations are comparable to or smaller than the beams. The spatial agreement suggests that these tracers sample related central regions, although their emissivities depend differently on excitation, abundance, and shock processing.

The contrast with $^{13}$CO is stronger: at the adopted contour levels, BIMA $^{13}$CO $J=1$--0 and $J=2$--1 emission extends over much larger areas than the detected VLA SiO, while their brightness peaks are consistent within the angular resolution (Figure~\ref{SiO-CO-map}; Table~\ref{tab:sio-13co-comparison}). The distribution is qualitatively consistent with $^{13}$CO tracing more widespread molecular gas and SiO tracing localized material with favorable excitation or enhanced gas-phase abundance \citep{Bolatto_2013,Schilke_1997}. A single SiO transition cannot distinguish the relative contributions of density, excitation, and shocks.

These comparisons describe the detected emission rather than intrinsic source sizes. The VLA SiO and BIMA maps differ in frequency, $uv$ coverage, synthesized beam, sensitivity, and recoverable angular scale. The principal SiO $3\sigma$ contour spans about $17.8\arcsec\times15.0\arcsec$, within the estimated VLA maximum recoverable angular scale of approximately $25\arcsec$, but fainter extended SiO emission could be filtered or fall below the noise. Without a matching single-dish SiO $v=0$, $J=1$--0 measurement, its missing-flux fraction remains unknown.

The spatial and velocity correspondence between compact SiO emission and the more extended molecular-line emission makes a physical association plausible. The existing comparisons leave room for a chance superposition and provide no independent diagnostic of a dynamical interaction, such as a shock interface or a continuous velocity pattern connecting the two scales. The origin of the extended gas is considered below using additional published evidence.

\subsection{Implications for the Nature of I19312}
\label{sec:discussion_nature}

The present VLA data establish the absolute position of the compact SiO maser source and reveal the velocity-dependent structure of thermal SiO emission. Comparison with the published BIMA CS, SO, and $^{13}$CO maps \citep{Nakashima_2005} places these new measurements in the larger-scale molecular context described in Section~\ref{sec:discussion_environment}.

Independent continuum and molecular-line observations by \citet{Gong_2026} detected cold dust and deuterated species (DCO$^+$, DCN, DNC, and HDCO), supporting their interpretation that a substantial fraction of the extended reservoir is cold interstellar material. That inference concerns the surrounding gas and is based primarily on their observations, rather than on the present VLA SiO data.

Taken together, these observations make an association between the compact SiO-emitting region and the extended reservoir plausible, while direct dynamical interaction remains to be demonstrated. The evolutionary origin of the central source is a separate question from the origin of the surrounding gas.

The SiO masers and central thermal SiO are consistent with an evolved-star-like or merger-related object. Meanwhile, the large molecular mass and cold interstellar component inferred from earlier studies \citep{Nakashima_2016,Gong_2026} disfavor explaining the entire reservoir as mass loss from a single isolated AGB star or RSG. An evolved or merger-related object embedded in molecular-cloud material remains viable alongside a star-forming interpretation.

The merger-remnant scenario of \citet{Qiu_2023} is motivated by the possibility of compact, non-spherical molecular structures in merger ejecta \citep{Kami_ski_2018}, but direct evidence of a past eruption is still lacking for I19312. Conversely, the candidate Orion~KL analogy of \citet{Gong_2026} describes the molecular environment and outflow phenomenology without uniquely identifying the central source as a massive YSO. The present SiO measurements primarily constrain the central molecular structure, leaving the evolutionary classification open.

I19312 thus exhibits a compact, velocity-dependent SiO structure within a far more extended molecular environment. These results challenge the simplest isolated, spatially uniform spherical mass-loss picture and identify structural constraints for future models without establishing a unique evolutionary origin.

\section{Conclusions}
\label{sec:conclusion}

The VLA Q-band SiO $v=0$, 1, and 2, $J=1$--0 observations provide a new absolute maser position and the first interferometric imaging of thermal SiO $v=0$, $J=1$--0 emission toward I19312. Our main findings are:

\begin{enumerate}

\item
The principal $v=1$ and $v=2$ maser peaks occur at $V_{\rm LSR}=55.0$ and $53.4~\mathrm{km\,s^{-1}}$. We also detect a weak near-systemic $v=1$ feature at $37.6~\mathrm{km\,s^{-1}}$ and a secondary $v=2$ component at $44.6~\mathrm{km\,s^{-1}}$. Neither has a clear counterpart in the published comparison spectra, which sample different epochs and observational conditions.

\item
The representative maser position, measured from the principal $v=1$ feature, is ${\rm RA(J2000)}=19^{\rm h}33^{\rm m}24.243^{\rm s}$, ${\rm Dec(J2000)}=+19^{\circ}56\arcmin55.59\arcsec$, with an estimated absolute accuracy of order $0.1\arcsec$. It agrees, within the available accuracy, with both the integrated thermal SiO peak and the proper-motion-corrected VERA H$_2$O maser position, locating them in the same central region on the VLA resolution scale.

\item
Thermal SiO is detected from approximately $V_{\rm LSR}=5$ to $55~\mathrm{km\,s^{-1}}$ within the analyzed spectrum; emission at the lowest velocity leaves the intrinsic low-velocity boundary uncertain. Its central concentration changes with velocity, and the brightest channels peak $1$--$3\arcsec$ northwest of the maser position. This behavior suggests a more complex distribution than the simplest spatially uniform spherical expansion, although the observed single SiO transition does not specify the underlying dynamical geometry.

\item
The observed SiO contours overlap several projected components of the morpho-kinematic model of \citet{Qiu_2023}. The SHAPE projections provide a useful geometric comparison but contain no physical SiO excitation or radiative-transfer prescription, so the assignment of SiO emission to individual model components remains open.

\item
Comparison with published BIMA maps \citep{Nakashima_2005} places the principal SiO, CS, and SO peaks in the same northwestern region and shows that the detected SiO is more centrally concentrated than $^{13}$CO. Their spatial and velocity correspondence suggests a possible association between the compact central system and the extended reservoir, while direct dynamical interaction remains unconfirmed. Continuum and molecular-line evidence for a cold interstellar component in that reservoir derives primarily from \citet{Gong_2026}. The present SiO data constrain the central molecular structure but leave the evolutionary identity of I19312 unresolved.

\end{enumerate}

The main observational limitations are the finite angular resolution, incomplete low-velocity coverage, and sensitivity to faint extended emission. Comparisons among VLA and BIMA maps describe threshold-dependent detected contours rather than deconvolved source sizes; a matched single-dish SiO $v=0$, $J=1$--0 measurement would be needed to quantify missing extended flux.

Future observations should prioritize high-angular-resolution imaging of multiple molecular transitions to constrain the excitation and kinematics of the central gas, and phase-referenced, multi-epoch VLBI astrometry to measure SiO maser motions. These measurements would help clarify the structure of the compact SiO-bearing system and its relationship to the extended molecular environment.

\begin{acknowledgements}
This work is supported by the National SKA Program of China (No. 2025SKA0120100).
JN acknowledges financial support from the ``One Hundred Top Talent Program of Sun Yat-sen University'' under grant No. 71000-18841229.
YZ acknowledges financial support from the National Natural Science Foundation of China (NSFC; Nos. 12473027 and 12333005) and the Guangdong Basic and Applied Basic Research Foundation (No. 2024A1515010798).
We thank Jian-Jie Qiu for helpful advice on generating the SHAPE model visualizations used in this study.
This research has made use of the NASA/IPAC Infrared Science Archive (IRSA), which is funded by the National Aeronautics and Space Administration and operated by the California Institute of Technology.
This research has made use of the CDS cross-match service, Strasbourg Astronomical Observatory, France.
OpenAI's ChatGPT was used to assist with language editing, LaTeX/source consistency checks, reference and cross-reference consistency checks, and final proofreading. All AI-assisted output was reviewed and verified by the authors, who take full responsibility for the scientific content and final wording of the manuscript.
\end{acknowledgements}

\bibliographystyle{raa}
\bibliography{ms2026-0631}

\label{lastpage}

\end{document}